\documentclass[aps,prb,reprint,letterpaper,superscriptaddress,amsmath,amssymb,floatfix]{revtex4-2}

\usepackage{amsthm,bm}
\usepackage{graphicx}
\usepackage{xcolor}
\usepackage{tabularx}
\usepackage{array}
\usepackage{url}
\usepackage[colorlinks=true,allcolors=blue]{hyperref}

\newcommand{\mm}{\mathbf{m}}
\newcommand{\kk}{\mathbf{k}}
\newcommand{\rr}{\mathbf{r}}
\newcommand{\RR}{\mathbf{R}}
\newcommand{\EE}{\mathbf{E}}
\newcommand{\XX}{\mathbf{X}}
\newcommand{\Vt}{\tilde V}
\newcommand{\rret}{\mathrm{ret}}
\newcommand{\radv}{\mathrm{adv}}
\newcommand{\Tr}{\operatorname{Tr}}
\newcommand{\de}{\Delta\varepsilon}
\newcommand{\units}{\,$\mu$A\,nm\,V$^{-2}$}

\begin{document}

\title{Magnetic injection and Coulomb ballistic photocurrents from excitons\\ in a proximitized MoS$_2$ monolayer}

\author{Yusuf Wicaksono}
\email{Contact author: WICAKSONO.Yusuf@nims.go.jp}
\affiliation{International Center for Materials Nanoarchitectonics (WPI-MANA), National Institute for Materials Science, 1-1 Namiki, Tsukuba, Ibaraki 305-0044, Japan}
\author{Toshikaze Kariyado}
\email{Contact author: KARIYADO.Toshikaze@nims.go.jp}
\affiliation{International Center for Materials Nanoarchitectonics (WPI-MANA), National Institute for Materials Science, 1-1 Namiki, Tsukuba, Ibaraki 305-0044, Japan}

\date{\today}

\begin{abstract}
When time-reversal symmetry is broken, linearly polarized light drives an injection current: a dc photocurrent that grows
with the carrier relaxation time $\tau$ and reverses with the magnetization $\mm$. We develop a many-body theory of such
$\tau$-proportional photocurrents at the level of the Bethe--Salpeter equation and apply it to monolayer MoS$_2$ whose
bottom sulfur layer is exchange-coupled to a ferromagnet. An exact time-reversal identity separates, within one
calculation, the magnetic injection current (odd in $\mm$) from a Coulomb ballistic current (even in $\mm$) that arises from
the electron--hole interaction. An isolated bound exciton carries no in-plane injection current, and at the bright A exciton
the injection current is about $10^{-3}$ of its band-nesting peak: the current comes from continuum states, including the
band-nesting exciton resonance, which the electron--hole interaction shifts down by 0.3--0.8\,eV
without enhancing it by large factors. For in-plane $\mm$, which breaks the threefold symmetry within each valley,
unpolarized light drives a current along $\hat z\times\mm$ that exceeds the residual shift and ballistic currents by
factors of 44--62 and 7--32 and remains dominant from suspended to hBN-encapsulated MoS$_2$. An exchange field calibrated
to first-principles calculations for MoS$_2$/CrBr$_3$ gives peak currents within about a factor of two of the model and
keeps the injection current dominant. For
out-of-plane $\mm$ the exchange field converts the pure valley current driven by linear light into a charge current,
which flows perpendicular to the shift current for every linear polarization. Both signatures can be isolated by
reversing $\mm$.
\end{abstract}

\maketitle

\paragraph*{Introduction.}
In a noncentrosymmetric crystal, light generates a dc current without bias, the bulk photovoltaic effect. Two
second-order mechanisms dominate~\cite{SS00}. The shift current comes from the real-space displacement of charge in an
interband transition and does not depend on scattering. The injection current comes from carriers injected with
an asymmetric velocity distribution; it grows linearly with the momentum relaxation time $\tau$. In time-reversal
($\mathcal T$) symmetric crystals the injection current requires circularly polarized light. When $\mathcal T$ is broken,
linearly polarized light drives a \emph{magnetic} injection current that is odd in the magnetization
$\mm$~\cite{Zhang19,Holder20,Ahn20,WY21,WangQian20}. Switchable photocurrents of this type have recently been
reported in the layered magnets CrI$_3$~\cite{Nie26}, CrSBr~\cite{Dong26}, and MnPSe$_3$~\cite{Tian26}. Magnetic
proximity offers a more flexible route, since a ferromagnetic substrate can break $\mathcal T$ in a nonmagnetic
semiconductor with a large photoresponse~\cite{Mu23}. Nonlinear photovoltaic effects at an interface with broken inversion
and time-reversal symmetry were reported for MoS$_2$ on the antiferromagnet CrPS$_4$~\cite{Asada25}.

Transition-metal dichalcogenide (TMD) monolayers are natural hosts. They lack inversion symmetry, carry valley-contrasting
optical selection rules, and their optical response is dominated by tightly bound excitons. Excitonic effects on the
\emph{shift} current have been studied theoretically~\cite{MN16} and computed from first
principles~\cite{Chan21,Ruan24,EP24}, and the electron--hole interaction is known to add a Coulomb ballistic
current~\cite{BIS82,Sturman20,DR21} that can exceed the shift current in TMDs~\cite{BI26}. Coulomb effects on the valley
photogalvanic effect have been studied in model calculations~\cite{Kovalev24}, but a many-body theory of the
\emph{injection} current that treats bound and continuum excitons on an equal footing has been lacking.
This leaves three questions open: Do bound excitons inject current? How can the magnetic injection current be separated from the
Coulomb ballistic current, which also grows with $\tau$? And what sets the size and direction of the current in a
proximitized TMD?

We answer them with a theory of the $\tau$-proportional photocurrents based on the Bethe--Salpeter equation (BSE) and
show that (i) an exact time-reversal identity separates the magnetic injection and Coulomb ballistic currents in a single
calculation, (ii) an isolated bound exciton carries no in-plane injection current, and (iii) out-of-plane exchange converts the pure
valley current driven by linear light into a charge current, whereas in-plane exchange breaks the threefold symmetry
within each valley. For monolayer MoS$_2$ with layer-selective exchange, as computed
for a CrBr$_3$ substrate, we predict
an unpolarized-light current along $\hat z\times\mm$ that reverses with $\mm$, and a polarization rule that separates
injection from shift current for out-of-plane $\mm$.

\begin{figure*}[t]
\includegraphics[width=\textwidth]{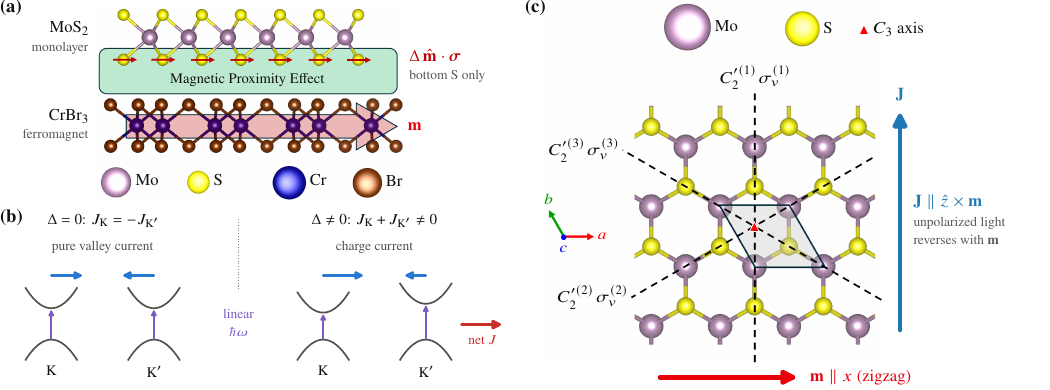}
\caption{(a) Monolayer MoS$_2$ on the ferromagnet CrBr$_3$ (side view). The exchange field of the magnet acts on the
bottom S layer only [$\Delta\,\hat{\mm}\cdot\bm\sigma$ in Eq.~\eqref{eq:H0}], which breaks the horizontal mirror and
$\mathcal T$; $\mm$ is drawn in plane (CrBr$_3$ needs an in-plane field for this). (b) Mechanism for $\mm\parallel z$. Linearly polarized light drives opposite currents in the K and K$'$ valleys (a pure
valley current). Out-of-plane exchange makes the two valleys inequivalent, and a net charge current remains. (c) Top view with the
symmetry elements of the pristine layer: the $C_3$ axis (red triangle) and the mirrors $\sigma_v^{(i)}$, which contain the twofold axes
$C_2'^{(i)}$. For $\mm\parallel x$ (zigzag) only $\sigma_v^{(1)}$ remains; it maps K onto K$'$, and unpolarized light drives a
current along $\hat z\times\mm$ (with a sign that depends on $\hbar\omega$) that reverses with $\mm$.}
\label{fig:concept}
\end{figure*}

\paragraph*{Model.}
We describe MoS$_2$ by a 22-orbital Wannier Hamiltonian $H_{\rm TB}(\kk)$ (Mo-$d$ and S-$p$ spinor orbitals) obtained
from fully relativistic density-functional theory (DFT) calculations (Quantum ESPRESSO~\cite{QE17}, PBEsol~\cite{PBEsol},
projector-augmented waves, $a=3.14$\,\AA) and
Wannier90~\cite{Marzari12,W90} on a $72\times72$ mesh, and symmetrized to $D_{3h}$ [Supplemental Material (SM)~\cite{SMnote}, Sec.~S1]. A ferromagnetic substrate exchange-couples to the
adjacent sulfur layer [Fig.~\ref{fig:concept}(a)], which we model as
\begin{equation}
 H_0(\kk)=H_{\rm TB}(\kk)+\Delta\sum_{i\in{\rm S_{bot}}}\hat{\mm}\cdot\bm{\sigma}_i ,
 \label{eq:H0}
\end{equation}
acting on the S-$p$ orbitals of the bottom layer, with $\Delta=30$\,meV unless stated (we scan 10--100\,meV). For
$\mm\parallel z$ this splits the bright A transitions at K and K$'$ by 1.8\,meV (the band-edge gap by 3.6\,meV),
comparable to the valley splittings measured in TMD/magnet heterostructures~\cite{Zhong17,Seyler18}. Energies are
quoted relative to the free-particle gap $E_g=1.73$\,eV of the Wannier model at K. Quasiparticle corrections enter as a
rigid scissor, which only shifts all spectra~\cite{Nastos05}, plus the $\kk$ dependence of the HSE06
correction~\cite{Heyd03,Krukau06} relative to K, which raises the band-nesting region by 0.2--0.3\,eV (SM Sec.~S1).

Excitons are described by the BSE in the space of the six highest valence ($v$) and all eight conduction ($c$) bands of
the Wannier model ($6v\times8c$), with the bare exchange kernel and the Rytova--Keldysh direct kernel
$W(Q)=2\pi e^2/[Q(\varepsilon_{\rm env}+r_0Q)]$ of a layer between two dielectrics with mean dielectric constant
$\varepsilon_{\rm env}$~\cite{Rytova67,Keldysh79,Berkelbach13}. We use $r_0=35$\,\AA, close to the 34\,\AA{} extracted for
hBN-encapsulated MoS$_2$, for which $\varepsilon_{\rm env}=4.45$~\cite{Goryca19}. The A-exciton binding energy is 0.57\,eV for $\varepsilon_{\rm env}=1$
and 0.17\,eV for 4.5, compared with 0.22\,eV measured for hBN encapsulation~\cite{Goryca19} (SM Sec.~S2). We solve the BSE on an $n_k=72$ mesh
(248\,832 pair states) with the corrected bands by a Lanczos resolvent, which includes the full exciton spectrum. The
minimal basis of the two highest valence and two lowest conduction bands ($2v\times2c$) describes the A and B excitons, but
it misses transitions into higher conduction bands that overlap the band-nesting (C) exciton; with them the dominant lobe
of the injection current there changes sign for $\eta=50$\,meV, whereas $4v\times6c$ and $6v\times8c$ agree to within 20\,\% (SM Sec.~S2). The $\Delta$ and
$\mm$-direction scans use the PBEsol bands, which shift the C exciton by 0.2\,eV and the peak currents by at most
15\,\% (SM Sec.~S1). We use a
polarization linewidth $\eta=50$\,meV (25\,meV as a check) and $\tau=30$\,fs. Increasing $n_k$ from 72 to 99 changes
the peak currents by at most 6\,\% for $\eta=50$\,meV and up to 31\,\% (ballistic) for 25\,meV (SM Sec.~S2).

\paragraph*{Theory of $\tau$-proportional currents.}
We solve the semiconductor Bloch equations~\cite{HaugKoch} at the screened time-dependent Hartree--Fock level, which is
equivalent to the BSE at linear order, and keep the second-order dc carrier densities, which relax to equilibrium at rate $1/\tau$,
a proxy for momentum relaxation (SM Sec.~S3). For a field $\mathbf E e^{-i\omega t}+{\rm c.c.}$, the first-order interband polarization is
\begin{equation}
 P_{vc\kk}(\omega)=q\sum_N\frac{A^N_{vc\kk}\,\mathbf E\cdot\mathbf X^*_N}{\Omega_N-\hbar\omega-i\eta},\quad
 \mathbf X_N=\sum_{vc\kk}A^N_{vc\kk}\,\mathbf r_{vc}(\kk),
 \label{eq:P}
\end{equation}
where $A^N$ and $\Omega_N$ are the BSE eigenvectors and energies, $q=-e$, and $\mathbf r_{vc}$ are interband position
matrix elements. The key step is that the Coulomb terms in the second-order source combine into
$(\hbar\omega+i\eta-\varepsilon_{c\kk}+\varepsilon_{v\kk})P_{vc\kk}$, so that the electron--hole interaction enters the dc
densities only through $P$. The current is then
\begin{equation}
 J^\mu=\tau\,\frac{2\eta}{\hbar}\,\frac{q}{N_kA_c}\sum_\kk P^\dagger_\kk\,\tilde V^\mu(\kk)\,P_\kk ,
 \label{eq:J}
\end{equation}
where $N_k=n_k^2$ is the number of $\kk$ points, $A_c$ the unit-cell area, and $\tilde V^\mu=\tilde v^\mu_C\otimes\mathbb
1-\mathbb 1\otimes(\tilde v^\mu_V)^{T}$ the electron-minus-hole velocity in pair space (SM Sec.~S3). Its intraband coherences carry the
weight $w(D)=(1+iD/2\eta)/(1+iD\tau/\hbar)$ for bands split by $D$ at the same $\kk$, so the currents grow linearly with
$\tau$ up to small corrections. Coherences between bands split by $D\gg\hbar/\tau$ add a $\tau$-independent part, a
velocity-gauge piece of the shift current that is incomplete in any finite band window. We quote the $\tau$-proportional
part, obtained from $\tau=30$ and 100\,fs; the slope from 100 and 300\,fs changes the injection peaks by at most 2.3\,\%
and the ballistic peaks by 0.2\,\% (SM Sec.~S2). We write $J^\mu=\sigma^{\mu;\nu\lambda}E^\nu E^{\lambda*}+{\rm c.c.}$, with $\sigma$ in
\units{} for a sheet. For unpolarized light we quote $\sigma_{\rm unpol}=\sigma^{y;xx}+\sigma^{y;yy}$, so that
$J_y=\sigma_{\rm unpol}|\mathbf E|^2$. Without the kernel, Eq.~\eqref{eq:J} reproduces the magnetic injection current of
Watanabe and Yanase~\cite{WY21} in the independent-particle approximation (IPA) to $3\times10^{-5}$. The shift current is obtained from the same BSE solution in the
exciton-state formalism of Refs.~\cite{Chan21,EP24} (SM Sec.~S2).

\begin{figure*}[t]
\includegraphics[width=\textwidth]{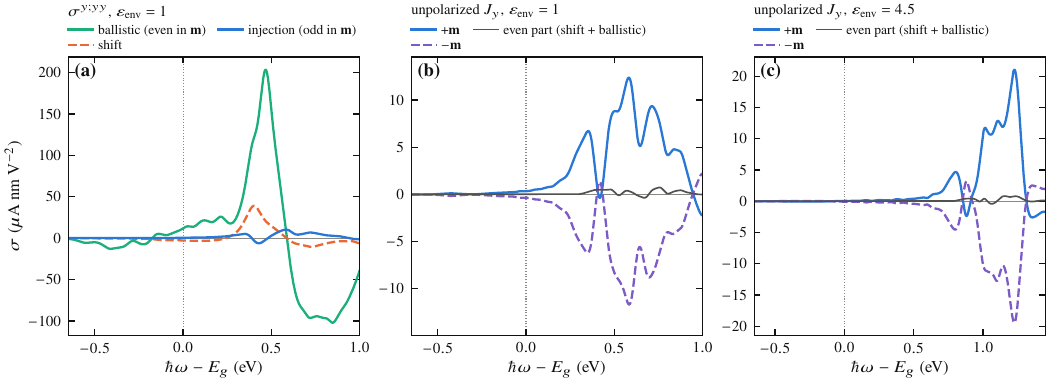}
\caption{Three currents from one BSE solution ($\mm\parallel x$, $\Delta=30$\,meV, $\eta=50$\,meV, $\tau=30$\,fs;
full BSE spectrum in the $6v\times8c$ basis, HSE-corrected bands).
(a) $\sigma^{y;yy}$ for $\varepsilon_{\rm env}=1$: Coulomb ballistic (even in $\mm$), shift, and magnetic injection (odd
in $\mm$) currents. (b) Unpolarized light, $\varepsilon_{\rm env}=1$: total $\sigma_{\rm unpol}$ for $+\mm$ and $-\mm$. (c) Same for
$\varepsilon_{\rm env}=4.5$ (hBN encapsulation).}
\label{fig:three}
\end{figure*}

\paragraph*{Injection versus ballistic current.}
Equation~\eqref{eq:J} contains two physically distinct currents, both proportional to $\tau$. Let ``ret'' denote the physical (retarded)
solution and ``adv'' Eqs.~\eqref{eq:P}--\eqref{eq:J} evaluated with $-i\eta\to+i\eta$ in Eq.~\eqref{eq:P} and $w\to w^*$, at fixed prefactor
$2\eta\tau/\hbar$. Complex conjugation of the equations of
motion together with $\mathcal T$ gives the exact identity
\begin{equation}
 J_\rret(-\mm)=-J_\radv(\mm),
 \label{eq:TR}
\end{equation}
so a single calculation yields both parts [Fig.~\ref{fig:three}(a)]:
\begin{equation}
 J_{\rm inj}=\tfrac12\big(J_\rret+J_\radv\big),\qquad J_{\rm ball}=\tfrac12\big(J_\rret-J_\radv\big),
 \label{eq:split}
\end{equation}
with conductivities $\sigma_{\rm inj}$, odd in $\mm$ (the magnetic injection current), and $\sigma_{\rm ball}$, even
in $\mm$ and present already in the pristine layer. In the IPA the population terms give $J_\rret=J_\radv$, so $\sigma_{\rm ball}$ comes only from intraband coherences and
stays below 1\,\% of its interacting value. With interactions
the outgoing-wave condition on the correlated pair ($\hbar\omega+i\eta$) differs from the incoming one, and $\sigma_{\rm ball}$ is
the Coulomb ballistic current of the linear photogalvanic effect~\cite{BIS82,Sturman20,BI26}. For the
continuum model of Ref.~\cite{BI26} our expression reproduces their ballistic-to-shift ratio to within about 2\,\% (SM Sec.~S9). An
explicit $-\mm$
calculation reproduces Eq.~\eqref{eq:TR} to $10^{-12}$. For unit coherence weight ($w=1$), $\sigma_{\rm ball}$ comes
in the exciton basis entirely from interfering nondegenerate excitons, weighted by both detunings from $\hbar\omega$; the
calculation includes the split-band corrections (SM Sec.~S4). A golden-rule
rate built from single-exciton states, as in Ref.~\cite{DR21}, is symmetric under $\kk\to-\kk$ when $\mathcal T$ is
conserved and gives no ballistic current, whereas a rate given by the local work of the external field alone gives a
ballistic current of similar size, though with a different line shape (SM Sec.~S6). This indicates that its magnitude is not
an artifact of the field self-excitation seen in real-time mean-field calculations~\cite{SR24}.

\begin{figure*}[t]
\includegraphics[width=\textwidth]{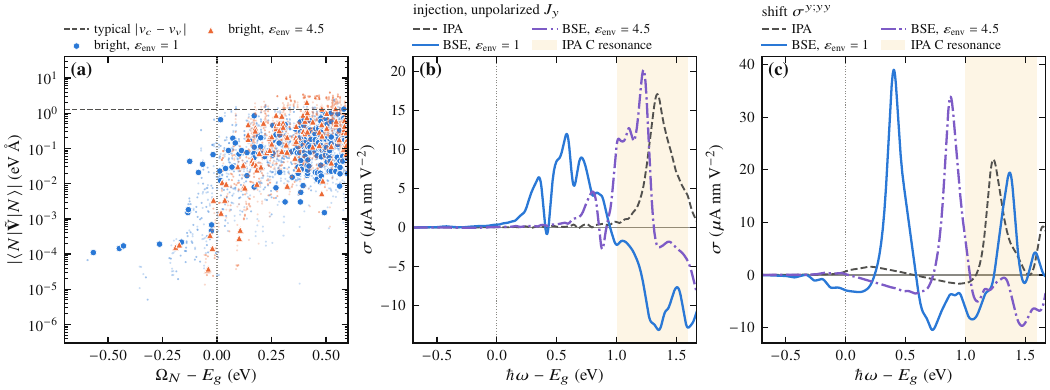}
\caption{Role of excitons. (a) Velocity expectation value $|\langle N|\tilde{\mathbf V}|N\rangle|$ ($\hbar$ times velocity, in eV\,\AA) of
each BSE eigenstate versus its energy $\Omega_N$ ($6v\times8c$ basis, all states up to $E_g+0.6$\,eV, HSE-corrected bands, $\varepsilon_{\rm env}=1$ and 4.5); large symbols mark bright states
(oscillator strength above 1\,\% of the maximum). Deeply bound excitons carry almost no velocity; the dashed line is a typical
$|v_c-v_v|$. (b) Unpolarized injection current ($\mm\parallel x$, $\eta=50$\,meV) from the full BSE spectrum in the
$6v\times8c$ basis for $\varepsilon_{\rm env}=1$ and 4.5, compared with the IPA in the same basis and $\kk$ mesh (dashed).
(c) Same for the shift current $\sigma^{y;yy}$. The shaded region marks the band-nesting (C) resonance of the IPA.}
\label{fig:exc}
\end{figure*}

\paragraph*{Isolated bound excitons do not inject.}
At an isolated resonance, $P_\kk\simeq c_NA^N_\kk$ and $\mathbf J\propto|c_N|^2\langle N|\tilde{\mathbf V}|N\rangle$. With the relative
coordinate $\mathbf R=\mathbf r_e-\mathbf r_h$, the direct kernel commutes with $\mathbf R$, so that
\begin{equation}
 \tilde{\mathbf V}\simeq\frac{i}{\hbar}\big[H_{\rm BSE},\mathbf R\big]-\frac{i}{\hbar}\big[K^{\rm x},\mathbf R\big],
 \label{eq:bound}
\end{equation}
where $K^{\rm x}$ is the electron--hole exchange kernel. For a bound (normalizable) eigenstate the first term has zero expectation
value: the electron--hole separation of a bound state cannot grow. A bound exciton therefore carries no in-plane injection
current, up to small exchange, band-truncation, and coherence-weight ($w\neq1$) corrections. Figure~\ref{fig:exc}(a)
tests this for the states up to $E_g+0.6$\,eV in the $6v\times8c$ basis: $|\langle
N|\tilde{\mathbf V}|N\rangle|\le2\times10^{-4}$\,eV\,\AA{} for the A $1s$ excitons, compared with a median of
0.1--0.2\,eV\,\AA{} for continuum states and 1.3\,eV\,\AA{} for a typical $|v_c-v_v|$. States within $\sim$0.1\,eV of the
continuum edge show larger values, which we attribute to radii the mesh does not resolve.

On a bound resonance, $\hbar\omega=\Omega_N$, the driven polarization also contains off-resonant admixtures
$c_M\simeq q\,\mathbf E\cdot\mathbf X^*_M/(\Omega_M-\Omega_N)$. The resonant amplitude $c_N=\pm i\,q\,\mathbf E\cdot\mathbf
X^*_N/\eta$ changes sign between the retarded and advanced solutions, whereas $c_M$ does not. The leading interference term,
of order $1/(\eta\,|\Omega_M-\Omega_N|)$, therefore cancels in $\sigma_{\rm inj}$ and survives only in $\sigma_{\rm ball}$
[Eq.~\eqref{eq:split}; for $w=1$, SM Sec.~S5]. At a bound-exciton resonance the magnetic injection current is thus doubly suppressed: the resonant
term vanishes by Eq.~\eqref{eq:bound}, and the interference term is purely ballistic. A finite current at a bound
resonance thus reflects coherences of the driven state, not a velocity of the bound exciton. Numerically, at the bright A $1s$
exciton of the suspended layer the injection current $\sigma^{y;yy}$ is of order $10^{-3}$ of its peak at the
band-nesting (C) resonance, while the ballistic current $\sigma^{y;yy}$ ($-5.4$\units) remains finite
[Fig.~\ref{fig:three}(a)]. Its even part (ballistic plus shift) is nearly independent of the linear polarization, and the
odd part is at most about 1\,\% of it ($\eta=50$\,meV; SM Sec.~S5). This is a sharp prediction: under linearly polarized light the in-plane photocurrent at the A
exciton resonance does not reverse with $\mm$ (measured along the even current, e.g., $J_y$ for light along $x$ or $y$). The contacted vertical photocurrent of Ref.~\cite{Nie26},
attributed to bound excitons, lies outside our model: contacts can dissociate excitons, whereas without
contacts no dc current flows out of plane, because the out-of-plane coordinate is bounded.

\paragraph*{Symmetry and valley mechanism.}
The bottom-layer exchange reduces $D_{3h}$ to the magnetic group $m$ for $\mm\parallel x$ (zigzag), $m'$ for
$\mm\parallel y$ (armchair), and $3m'$ for $\mm\parallel z$ (SM Sec.~S7). In $D_{3h}$ the shift current has a single independent
component $\sigma^{y;yy}=-\sigma^{y;xx}=-\sigma^{x;xy}$ and vanishes for unpolarized light. The magnetic injection current
obeys the same constraints with antiunitary operations acting with an extra sign. To leading order in $\Delta$, unpolarized
light therefore drives $\mathbf J_{\rm unpol}\parallel\hat z\times\mm$, which vanishes for $\mm\parallel z$, where only the hexapolar component
$\sigma^{x;xx}_{\rm inj}=-\sigma^{x;yy}_{\rm inj}=-\sigma^{y;xy}_{\rm inj}$ survives.

Splitting the $\kk$ sum in Eq.~\eqref{eq:J} into the K and K$'$ halves of the Brillouin zone shows the microscopic
origin. A single valley keeps $C_3$ but no mirror, so its current contains only two hexapolar parts,
$\mathcal A=\frac14(\sigma^{y;yy}-\sigma^{y;xx}-2\sigma^{x;xy})$ and
$\mathcal B=\frac14(\sigma^{x;xx}-\sigma^{x;yy}-2\sigma^{y;xy})$. In the pristine layer, mirror and time-reversal symmetry make
$\mathcal A$ purely ballistic and valley-even, and $\mathcal B$ injection-like and valley-odd, $\mathcal B_{K'}=-\mathcal
B_K$ (SM Sec.~S8). The injection-like current of linearly polarized light is thus a pure valley current~\cite{SZX15}, $|\mathcal
B_K|$ up to $\sim$85\units{} in the IPA and $\sim$110\units{} with excitons ($\varepsilon_{\rm env}=1$, PBEsol bands).
Out-of-plane $\mm$ makes the valleys inequivalent and converts part of it into a charge current
[Fig.~\ref{fig:concept}(b)]: the valley splitting $\delta$ gives $\mathcal B_{\rm tot}\simeq-\delta\,\partial\mathcal
B_K/\partial(\hbar\omega)$, and a single fitted $\delta=1.6$\,meV, close to the 1.8\,meV splitting of the A transitions, reproduces the IPA
charge current below $E_g+0.8$\,eV with correlation coefficient 0.85. A related conversion by spontaneous valley
polarization was proposed for twisted bilayer graphene~\cite{Penaranda25}. In-plane $\mm$ leaves the valleys equivalent,
because the remaining mirror maps K onto K$'$; it instead breaks $C_3$ within each valley, which produces the vector
(unpolarized) component.

\begin{figure*}[t]
\includegraphics[width=\textwidth]{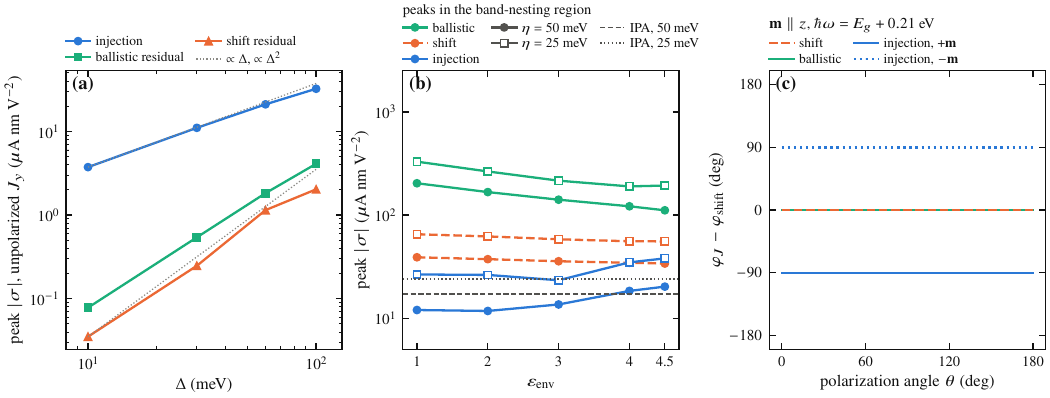}
\caption{Predictions. (a) Peak unpolarized current versus exchange $\Delta$ ($\mm\parallel x$, $\varepsilon_{\rm env}=1$,
$\eta=50$\,meV, full spectrum, PBEsol bands): the injection
current grows as $\Delta$, the residual shift and ballistic currents faster (dotted guides: $\propto\Delta$ and $\propto\Delta^2$). (b) Peak currents
in the band-nesting region (full spectrum) versus $\varepsilon_{\rm env}$ ($\mm\parallel x$; 4.5 corresponds to hBN encapsulation) for $\eta=50$\,meV (filled) and 25\,meV (open):
ballistic and shift $\sigma^{y;yy}$, and unpolarized injection. Horizontal lines mark the IPA injection peak for
$\eta=50$ (dashed) and 25\,meV (dotted). (c) $\mm\parallel z$ (BSE, $\varepsilon_{\rm env}=1$, full spectrum, PBEsol
bands, $\hbar\omega=E_g+0.21$\,eV at the C exciton): direction of each current
relative to the shift current as a function of the linear polarization angle $\theta$. The injection current is
perpendicular to the shift current for every polarization and flips by $180^\circ$ with $\mm$; the ballistic current is
parallel to the shift current. All panels: $6v\times8c$ basis.}
\label{fig:pred}
\end{figure*}

\paragraph*{Three currents in MoS$_2$.}
For $\mm\parallel x$, linear polarization along $y$, and the suspended layer [Fig.~\ref{fig:three}(a)], the Coulomb
ballistic current dominates ($+203$\units{} at $E_g+0.47$\,eV), followed by
the shift current ($+39.0$\units) and the magnetic injection current ($+10.4$\units). Both peaks
lie on the band-nesting resonance discussed below. There the ballistic and shift currents are parallel; in
the continuum below they are antiparallel, as found in the two-band theory of Ref.~\cite{BI26} (SM Sec.~S9).
The ballistic current exceeds the shift current at all screening strengths, by a
factor of 5.2 for $\varepsilon_{\rm env}=1$ and 3.3 for $\varepsilon_{\rm env}=4.5$. Unpolarized light removes most of the
even-in-$\mm$ currents [Fig.~\ref{fig:three}(b)]. The injection current reaches $|\sigma_{\rm unpol}|=12.0$\units, against
residual even parts of at most 0.56 (ballistic) and 0.24\units{} (shift). At the injection peak they partly cancel for the
suspended layer and add for hBN, and amount to 3\,\% and 4\,\% of the injection current (SM Sec.~S9), so the total
current reverses almost completely with $\mm$. The injection current grows
linearly with $\Delta$, the residual shift and ballistic currents faster, close to $\Delta^2$ for small $\Delta$
[Fig.~\ref{fig:pred}(a)]. The injection-to-shift ratio for unpolarized light is 44--62 at $\Delta=30$\,meV
($\varepsilon_{\rm env}=1$--4.5, both linewidths) and therefore increases for weaker exchange; the injection-to-ballistic
ratio is 7--32 (SM Table~S9).

\paragraph*{Band-nesting exciton: red shift, no large enhancement.}
The strong BSE features near $E_g+0.4$--0.6\,eV at $\varepsilon_{\rm env}=1$ come from the band-nesting (C)
exciton~\cite{Carvalho13,Qiu13}, a resonance inside the A and B continuum. Its polarization weight lies far from the K points (mean $|\kk-{\rm K}|=0.61$\,\AA$^{-1}$),
where the conduction and valence bands run parallel. In the IPA the same resonance lies at $E_g+1.24$\,eV (shift) and
$E_g+1.34$\,eV (injection) [Figs.~\ref{fig:exc}(b),(c)]. In the same basis and
$\kk$ mesh, excitons enhance the shift current moderately ($+39.0$ versus $+22.0$\units, a factor 1.78), within the
bound of 2 derived in Ref.~\cite{BI26}. The injection current is smaller than in the IPA (12.0 versus 17.1\units) and
has a bipolar, dispersive line shape. The C exciton itself carries an injection current of the opposite sign to the IPA
resonance, which is resolved for $\eta=25$\,meV ($-26.6$\units{} at $E_g+0.41$\,eV), while transitions into higher conduction
bands add features of the IPA sign 0.1--0.4\,eV above it, which dominate for $\eta=50$\,meV. Screening reduces the red shift: the absorption maximum moves from $E_g+0.43$\,eV ($\varepsilon_{\rm env}=1$) to
$E_g+0.91$\,eV (4.5), compared with $E_g+1.25$\,eV in the IPA. In the band-nesting region the peak shift current is 1.5--2.0
times the IPA value and the peak injection current 0.7--1.6 times, at all screening strengths and both linewidths. Excitons thus
redistribute the band-nesting response but do not enhance the injection current by large factors.

\paragraph*{Dielectric screening and magnitudes.}
The injection current survives dielectric screening, and in the model its peak grows: the unpolarized peak rises from 12.0
($\varepsilon_{\rm env}=1$) to 20.3\units{} (4.5, hBN encapsulation; $\eta=50$\,meV), always with the same sign
[Figs.~\ref{fig:three}(c) and \ref{fig:pred}(b); SM Table~S9]. For hBN it lies near $E_g+1.23$\,eV, 0.3\,eV above the weakly
red-shifted C exciton; at the absorption maximum itself the
current decreases from 6.4 to 3.5\units. Under linearly polarized light the shift current $\sigma^{y;yy}$ stays at $+33.9$\units, and the Coulomb
ballistic current falls from 203 to 111\units{} but remains the largest current. For an
estimate, $J=\sigma I/(c\varepsilon_0)$ for linear and $J_y=\sigma_{\rm unpol}I/(2c\varepsilon_0)$ for unpolarized light of
intensity $I$, so that $\sigma=1$\units{} gives a sheet current density of 3.8\,pA\,$\mu$m$^{-1}$ at 1\,kW\,cm$^{-2}$. The
unpolarized injection current is then $\sim$23\,pA\,$\mu$m$^{-1}$ for
suspended and $\sim$38\,pA\,$\mu$m$^{-1}$ for hBN-encapsulated MoS$_2$, and 100 times larger for 1\,mW focused to
1\,$\mu$m$^2$.

\paragraph*{MoS$_2$ on CrBr$_3$.}
CrBr$_3$ induces measurable proximity effects in MoSe$_2$~\cite{Ciorciaro20,Lyons20}. To test the model exchange, we computed MoS$_2$ on a CrBr$_3$ monolayer (three registries, PBEsol with D3
dispersion~\cite{Grimme10,Grimme11} and $U=3$\,eV on Cr~\cite{Dudarev98}; SM Sec.~S10). The bottom S atoms carry twenty
times larger induced moments than the top ones, which confirms the layer selectivity, but the exchange is orbital
resolved: it acts mainly through the bottom-S $p_z$ orbital and is four to five times stronger for conduction than for
valence states. Mapped onto the Wannier model, it splits the bright A transitions for $\mm\parallel z$ by $-0.6$\,meV,
opposite in sign to the model, so the sign of the valley splitting depends on the interface. With this exchange the full
BSE calculation gives the same C line shape, and the peak unpolarized injection current is 0.7--1.3 times the
$\Delta=30$\,meV value for $\varepsilon_{\rm env}=1$--4.5 (1.2--2.3 for $\eta=25$\,meV). It does not grow with
screening (14.9 and 14.4\units{} for $\varepsilon_{\rm env}=1$ and 4.5), but stays 13--16 and 40--45 times the
residual ballistic and shift currents. In the IPA the peak does not
depend on $U$ (2--4\,eV) but drops to 0.71 (0.50) of its value when MoS$_2$ moves 0.2 (0.4)\,\AA{} away from CrBr$_3$.
At the computed geometry the model with $\Delta=30$\,meV thus represents this interface within about a factor of two.

\paragraph*{Experimental signatures.}
Two geometries isolate the magnetic injection current. For in-plane $\mm$, unpolarized light drives a current along
$\hat z\times\mm$ that reverses with $\mm$ [Figs.~\ref{fig:concept}(c), \ref{fig:three}(b)], while the shift and ballistic
currents nearly vanish. Suitable substrates are insulating ferromagnets with in-plane moments, such as CrCl$_3$,
or CrBr$_3$ and CrI$_3$ in a tilted field; a rectangular magnet such as CrSBr also breaks $C_3$. For
$\mm\parallel z$, the operation that combines a vertical mirror with $\mathcal T$ forces the injection current to be odd,
and the shift and ballistic currents even, under that mirror. With $C_3$ this makes the injection current perpendicular to
the shift current for every linear polarization [Fig.~\ref{fig:pred}(c)]. Without $C_3$, as for MoS$_2$ on the antiferromagnet CrPS$_4$~\cite{Asada25}, the rule still holds for light
polarized along or across the mirror plane: the injection current flows perpendicular to the mirror plane and the shift
and ballistic currents along it, and unpolarized light also drives an injection current perpendicular to that plane (SM
Sec.~S11). Since the current in Ref.~\cite{Asada25} was measured along the interface mirror plane, a magnetic injection
current should appear in the perpendicular component and reverse between the two antiferromagnetic interface
configurations. Finally, the $\tau$ dependence (through temperature or disorder) separates the
injection and ballistic currents from the shift current, and $\mm$ reversal separates injection from both.

\paragraph*{Conclusion.}
We have developed a BSE theory of the $\tau$-proportional photocurrents in magnetic semiconductors. A time-reversal
identity separates the magnetic injection current from the Coulomb ballistic current in one calculation. An isolated bound exciton
carries no in-plane injection current; at the bright A exciton the injection current is about $10^{-3}$ of its peak.
Out-of-plane exchange converts the pure valley current of linear light into a charge
current, and in-plane exchange breaks the threefold symmetry within each valley. In proximitized MoS$_2$ the latter yields
an unpolarized-light current along $\hat z\times\mm$ that is 44--62 times larger than the residual shift current. Excitons
redistribute the band-nesting response, enhance the shift current moderately, and add a large Coulomb ballistic
current, but they do not enhance the injection current by large factors; capturing them requires a band window beyond the
two-band-pair basis. The formalism applies directly to other excitonic magnets and heterostructures. For
MoS$_2$/CrBr$_3$ the main remaining uncertainties are the interlayer distance and the registry. Exciton dissociation by
phonons and contacts is not included here.

\paragraph*{Acknowledgments.}
The calculations in this study were performed on the Numerical Materials Simulator at NIMS. This work was supported by
JSPS KAKENHI Grant No.~JP24K06968 from MEXT, Japan.

\paragraph*{Data availability.}
The data that support the findings of this article are not publicly available. The data are available from the authors
upon reasonable request.

\nocite{DalCorso14,GB86,Hamann13,vanSetten18,Timrov20,Sohier17}

\bibliography{refs_arxiv}

\clearpage
\onecolumngrid
\begin{center}
\vspace*{-1.175em}
{\large\bfseries Supplemental Material for ``Magnetic injection and Coulomb ballistic photocurrents from excitons in a proximitized \texorpdfstring{MoS$_2$}{MoS2} monolayer''\par}
\vspace{1.25em}
{\spaceskip=4.91pt\relax Yusuf Wicaksono\textsuperscript{1}\textsuperscript{,\,}\textsuperscript{\hyperlink{SMfn1}{$\ast$}} and Toshikaze Kariyado\textsuperscript{1}\textsuperscript{,\,}\textsuperscript{\hyperlink{SMfn2}{$\dagger$}}\par}
\vspace{0.35em}
{\small\itshape $^{1}$International Center for Materials Nanoarchitectonics (WPI-MANA),\\
National Institute for Materials Science, 1-1 Namiki, Tsukuba, Ibaraki 305-0044, Japan\par}
\vspace{0em}
{\small (Dated: \today)\par}
\vspace{0.75em}
\begin{minipage}{400pt}
\small\setlength{\parindent}{1em}\finalhyphendemerits=5000\relax
\indent This Supplemental Material provides the model details, the derivation of the $\tau$-proportional currents, the symmetry
analysis, the numerical methods and convergence tests, and additional results supporting the main-text conclusions on the
magnetic injection and Coulomb ballistic photocurrents of excitons in monolayer MoS$_2$ with layer-selective exchange.
The material is organized as follows.
Section~S1 describes the Wannier model, the proximity exchange, and the quasiparticle correction of the bands.
Section~S2 specifies the Bethe--Salpeter equation (BSE), the dielectric environment, the Lanczos and eigenstate solvers,
and the convergence with the band window and the $\kk$ mesh.
Section~S3 derives the $\tau$-proportional injection, ballistic, and shift currents from the semiconductor Bloch equations.
Section~S4 shows how time reversal separates the magnetic injection current from the Coulomb ballistic current within one
calculation.
Section~S5 shows that an isolated bound exciton carries no in-plane injection current and quantifies the velocity expectation value of
every exciton.
Section~S6 compares our generation rate with the bare-vertex and single-exciton golden-rule rates.
Section~S7 derives the symmetry-allowed tensor components for each magnetization direction and checks them numerically.
Section~S8 resolves the currents into the K and K$'$ valleys and describes the valley-to-charge conversion for
out-of-plane $\mm$ and the breaking of $C_3$ within each valley for in-plane $\mm$.
Section~S9 analyzes the band-nesting (C) exciton, benchmarks the ballistic current against the analytic two-band continuum
theory, and compares the full spectrum with truncated spectra.
Section~S10 derives the exchange of a MoS$_2$/CrBr$_3$ interface from first principles and repeats the current
calculation with it.
Section~S11 tests the polarization rules in a model with broken $C_3$ symmetry, as for MoS$_2$ on CrPS$_4$.
Finally, Section~S12 converts the sheet conductivities into currents for typical experimental conditions.\par
\end{minipage}
\end{center}
\vspace{0.952em}
\twocolumngrid

\setcounter{figure}{0}\setcounter{table}{0}\setcounter{equation}{0}
\renewcommand{\theHfigure}{S\arabic{figure}}
\renewcommand{\theHtable}{S\arabic{table}}
\renewcommand{\theHequation}{S\arabic{equation}}
\setcounter{page}{1}
\renewcommand{\thepage}{S\arabic{page}}

\setcounter{figure}{0}
\renewcommand{\thefigure}{S\arabic{figure}}

\setcounter{table}{0}
\renewcommand{\thetable}{S\arabic{table}}

\setcounter{equation}{0}
\renewcommand{\theequation}{S\arabic{equation}}

\section*{S1. Wannier model, proximity exchange, and quasiparticle gap}
\label{S:sec:model}

This section describes the Wannier model of monolayer MoS$_2$, the layer-selective proximity exchange of
main-text Eq.~(1), and the quasiparticle correction of the bands.

\begin{figure}[!b]
\vspace*{12.0pt}\vspace{-0.6em}\noindent\rule{0.2\columnwidth}{0.4pt}\\[0.2em]
{\footnotesize\raggedright
\hypertarget{SMfn1}{}\hspace*{1.33pt}$^{*}$\hspace{1.41pt}\,\href{mailto:WICAKSONO.Yusuf@nims.go.jp}{Contact author: WICAKSONO.Yusuf@nims.go.jp}\\[0.35pt]
\hypertarget{SMfn2}{}\hspace*{1.72pt}$^{\dagger}$\hspace{1.41pt}\,\href{mailto:KARIYADO.Toshikaze@nims.go.jp}{Contact author: KARIYADO.Toshikaze@nims.go.jp}\par}
\vspace{-0.21pt}
\end{figure}

\subsection*{S1.1. Density-functional calculations}

We use Quantum ESPRESSO~\cite{S:QE17} with the PBEsol functional~\cite{S:PBEsol},
fully relativistic projector-augmented-wave potentials (pslibrary 1.0.0~\cite{S:DalCorso14}), plane-wave cutoffs of 90\,Ry (wave functions) and
720\,Ry (charge density), and Marzari--Vanderbilt smearing of 0.01\,Ry. The monolayer ($a=3.140$\,\AA, PBEsol geometry) is
repeated with a period of 30\,\AA{} along $z$. The self-consistent calculation uses a $42\times42\times1$ mesh; a
non-self-consistent calculation on the $72\times72\times1$ mesh provides 50 spinor bands for the Wannierization.

\subsection*{S1.2. Wannier functions and symmetrization}

With Wannier90~\cite{S:Marzari12,S:W90} we construct 22 spinor Wannier functions
from Mo-$d$ and S-$p$ projections (outer disentanglement window from $-10$ to 4\,eV, inner window from $-10$ to 2\,eV on the DFT
energy scale; total spread 39.1\,\AA$^2$). The resulting tight-binding model breaks $C_3$ by up to 8\,meV in $H(\mathbf L)$
(lattice vector $\mathbf L$), whereas the mirrors $M_x$ ($x\to-x$) and $\sigma_h$ and time reversal hold to $2\times10^{-6}$\,eV. We average $H(\mathbf L)$ and the dipole
part of $\rr(\mathbf L)$ over the twelve operations of $D_{3h}$ and over time reversal, after projecting the Wannier centers onto
the atomic sites (shift $\le10^{-4}$\,\AA). The averaging changes the bands by at most 0.13\,meV and reduces all symmetry
residuals to $\sim10^{-15}$\,eV. The free-particle gap at K is $E_g=1.73$\,eV.

\subsection*{S1.3. Proximity exchange}

The exchange term of main-text Eq.~(1) adds $\Delta\,\hat\mm\cdot\bm\sigma$ to the on-site
spinor blocks of the three $p$ orbitals of the bottom S layer. We use $\Delta=30$\,meV unless stated and scan
$\Delta=10$--100\,meV. For $\mm\parallel z$ and $\Delta=30$\,meV the bright A and B transitions at K and K$'$ split by
$+1.8$ and $-1.8$\,meV, and the spin-forbidden transitions by $\pm10.6$\,meV. The exchange shifts the conduction spin states by
$\pm2.2$\,meV, more than half of their spin--orbit splitting (2.7\,meV), so the conduction doublet is reordered in one valley
and the band-edge gap splits by 3.6\,meV. Section~S10 derives the exchange of a MoS$_2$/CrBr$_3$ interface from
first principles.

\label{S:sec:qp}
\subsection*{S1.4. Quasiparticle correction: rigid scissor}

In the length gauge with fixed interband positions $\rr_{cv}$, a rigid scissor $s$ adds
$s\mathbb 1$ to $H_{\rm BSE}$. All $\Omega_N$ shift by $s$, while $A^N$, $v_c-v_v$, and the coherence weight $w$ [main-text Eq.~(3)] are unchanged, so every spectrum
in this work shifts rigidly~\cite{S:Nastos05}. We therefore quote energies relative to the free-particle gap of the Wannier
model at K, $E_g=1.73$\,eV. Anchoring the A exciton to its measured energy (1.9\,eV) gives $E_g^{\rm QP}\approx2.46$\,eV for
$\varepsilon_{\rm env}=1$ and $\approx2.07$\,eV for $\varepsilon_{\rm env}=4.5$ (HSE-corrected bands, Sec.~S2).

\subsection*{S1.5. $\kk$ dependence of the quasiparticle correction}

The HSE06 correction is not rigid. We performed a fully relativistic HSE06
calculation~\cite{S:Heyd03,S:Krukau06} ($\alpha=0.25$, $\omega=0.106$\,bohr$^{-1}$) for the same geometry with norm-conserving
PseudoDojo PBEsol potentials~\cite{S:Hamann13,S:vanSetten18}, a
$12\times12\times1$ $\kk$ mesh, a $4\times4\times1$ mesh for the exact-exchange $\mathbf q$ sum, a 360\,Ry cutoff for the Fock
operator, and the Gygi--Baldereschi treatment of the Coulomb singularity~\cite{S:GB86}. Compared with the semilocal eigenvalues of the same
run (before the exact-exchange cycles), HSE06 raises the direct gap at K from 1.73 to 2.20\,eV (+0.48\,eV) and the band-nesting transitions
on this mesh by 0.71--0.81\,eV. We fit the doublet-averaged valence and conduction shifts, $s_v(\kk)$ and $s_c(\kk)$, with
ten stars of hexagonal harmonics, subtract their values at K, and replace the Wannier Hamiltonian $H(\kk)$ by
\begin{equation}
 H_{\rm c}(\kk)=H(\kk)+s_c(\kk)\,\mathbb 1+\big[s_v(\kk)-s_c(\kk)\big]\Pi_v(\kk),
\end{equation}
where $\Pi_v$ projects onto all valence bands. Valence and conduction bands are separated by the
gap everywhere, so $\Pi_v$ is smooth and the band order is preserved. The correction is represented exactly on the
$72\times72$ mesh (reproduction error $3\times10^{-14}$\,eV); the Wannier functions and position matrix elements are
unchanged. The correction is diagonal in the band basis, so it changes the band energies and velocities but not the Bloch
states or the interband positions $\rr_{cv}$ that couple to the field. The gap at K stays at 1.7298\,eV, and on the $72\times72$ mesh the band-nesting transitions
($E_{cv}-E_g=0.9$--1.0\,eV) move up by 0.23\,eV on average (at most 0.30\,eV) relative to K.

\subsection*{S1.6. Effect of the quasiparticle correction on the currents}

\begin{figure*}[tp]
\centering
\includegraphics[width=\textwidth]{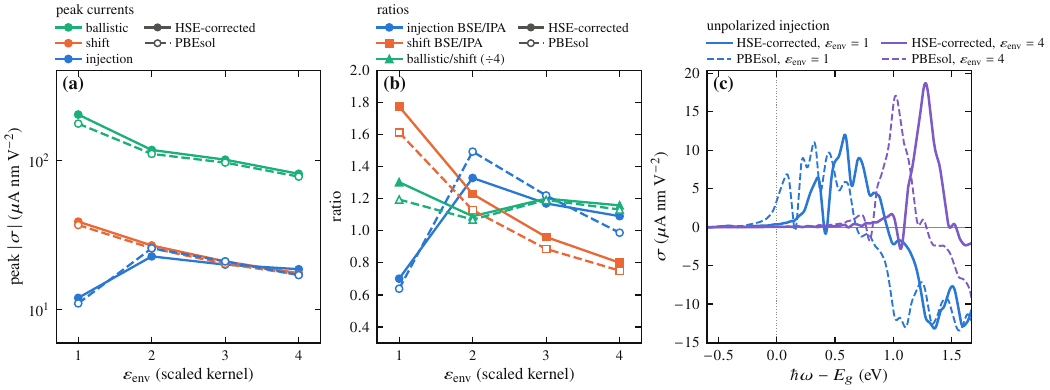}
\caption{Effect of the $\kk$-dependent HSE06 correction on the full-spectrum currents ($6v\times8c$, $\mm\parallel x$, $\Delta=30$\,meV,
$\tau=30$\,fs). Filled symbols and solid lines: corrected bands; open symbols and dashed lines: PBEsol bands. (a) Peak
currents versus $\varepsilon_{\rm env}$ ($\eta=50$\,meV). (b) Ratios of the BSE to the IPA peak (injection, shift) and
ballistic-to-shift ratio (divided by 4).
(c) Unpolarized injection current for $\varepsilon_{\rm env}=1$ and 4. For $\varepsilon_{\rm env}>1$ the scaled kernel of
Sec.~S2 is used.}
\label{S:fig:hsek}
\end{figure*}

Figure~\ref{S:fig:hsek} and Table~\ref{S:tab:hsek} compare the full-spectrum results
($6v\times8c$ basis, Sec.~S2) with and without the $\kk$-dependent correction. This test was done with the scaled kernel of Sec.~S2, which screens
more strongly than the standard kernel for $\varepsilon_{\rm env}>1$; the two kernels coincide at $\varepsilon_{\rm env}=1$. Near the A and B excitons, where the correction is small, the spectra are
unchanged; the bright A $1s$ exciton moves by 12\,meV for $\varepsilon_{\rm env}=1$ and by at most 5\,meV for
$\varepsilon_{\rm env}\ge2$. The C features move up by about 0.2\,eV, close to the IPA shift of the nesting region, and
the excitonic red shift of the C resonance at $\varepsilon_{\rm env}=1$ ($\approx0.8$\,eV) is unchanged. The shift current
changes by less than 6\,\%, as expected because the correction leaves the wave functions unchanged, and the injection and
ballistic peaks change by at most 12 and 15\,\%. (In the $2v\times2c$ basis the correction raised the injection and
ballistic peaks for $\varepsilon_{\rm env}\ge2$ by factors 1.35--2.0; in the converged band window this sensitivity is
absent.) The main text uses the corrected bands for all results except the $\Delta$ and $\mm$-direction scans.

\begin{table*}[tp]
\caption{Peak values ($6v\times8c$, $\mm\parallel x$, $\Delta=30$\,meV, $\eta=50$\,meV, $\tau=30$\,fs, \units) with PBEsol bands $\to$
HSE-corrected bands, with the scaled kernel of Sec.~S2. Signed values at the largest magnitude in the
band-nesting region (Sec.~S2); the
unpolarized injection current is $\sigma_{\rm unpol}=\sigma^{y;xx}+\sigma^{y;yy}$.}
\label{S:tab:hsek}
\begin{ruledtabular}
\begin{tabular}{cccccc}
$\varepsilon_{\rm env}$ & injection (unpol.) & ballistic $\sigma^{y;yy}$ & shift $\sigma^{y;yy}$ & injection BSE/IPA &
ballistic/shift \\
\hline
1 & $+11.0\to+12.0$ & $177\to203$ & $+37.0\to+39.0$ & $0.64\to0.70$ & $4.8\to5.2$ \\
2 & $+25.8\to+22.8$ & $-111\to-118$ & $+25.9\to+27.0$ & $1.49\to1.33$ & $4.3\to4.4$ \\
3 & $+21.1\to+20.1$ & $-97\to-101$ & $+20.3\to+21.1$ & $1.22\to1.17$ & $4.8\to4.8$ \\
4 & $+17.1\to+18.7$ & $-78\to-82$ & $+17.2\to+17.6$ & $0.99\to1.09$ & $4.5\to4.6$ \\
\end{tabular}
\end{ruledtabular}
\end{table*}

\section*{S2. Bethe--Salpeter equation and numerical details}
\label{S:sec:bse}

This section specifies the Bethe--Salpeter equation and the dielectric environment, describes the Lanczos
resolvent and the eigenstate solver, and tests the convergence with the band window and the $\kk$ mesh.

\subsection*{S2.1. Basis and kernel}

The BSE acts in the space of the six highest valence and all eight conduction bands of
$H_0(\kk)$ ($6v\times8c$) on an $n_k\times n_k$ mesh, i.e., $48n_k^2$ pair states (248\,832 at $n_k=72$). The minimal
basis of the two highest valence and two lowest conduction bands ($2v\times2c$, $4n_k^2$ states) appears only in
comparisons with the $6v\times8c$ results (band window and $\kk$ mesh below, truncated windows in Sec.~S9) and in
the near-gap $\kk$-mesh study of Sec.~S10. We use the
Tamm--Dancoff approximation, $H_{\rm BSE}=\de+K$ with $\de=\varepsilon_c-\varepsilon_v$ and $K=-K^{\rm d}+K^{\rm x}$, in the
spinor convention (no singlet factor of two). The direct term $K^{\rm d}$ uses point-like Wannier densities at the Wannier centers (snapped to the atomic sites), the Rytova--Keldysh
interaction of a layer between two dielectrics~\cite{S:Rytova67,S:Keldysh79,S:Berkelbach13} (standard kernel)
\begin{equation}
 W(Q)=\frac{2\pi e^2}{Q\,(\varepsilon_{\rm env}+r_0Q)},\qquad r_0=35\,\text{\AA},
\end{equation}
Wigner--Seitz images for the lattice sum, and the $Q=0$ term replaced by its average over the $\kk$-mesh patch. The exchange
term $K^{\rm x}$ uses the bare Coulomb interaction with the full complex Wannier form factors $\Lambda_{ab}(\mathbf L,\mathbf
G)=\langle w_{a\mathbf 0}|e^{i\mathbf G\cdot\rr}|w_{b\mathbf L}\rangle$, obtained from the DFT overlap matrices, for the 30 shortest nonzero reciprocal
lattice vectors ($|\mathbf G|\le6.1$\,\AA$^{-1}$).

\subsection*{S2.2. Dielectric environment}

For a monolayer between media with dielectric constants $\varepsilon_1$ and
$\varepsilon_2$, $\varepsilon_{\rm env}=(\varepsilon_1+\varepsilon_2)/2$, and the screening length $r_0$ is a property of the
layer~\cite{S:Berkelbach13}. Our $r_0=35$\,\AA{} is close to the 34\,\AA{} extracted from magneto-optics of hBN-encapsulated
MoS$_2$, for which $\varepsilon_{\rm env}=4.45$~\cite{S:Goryca19}. With the HSE-corrected bands the A-exciton binding energy is
0.57, 0.36, 0.26, 0.20, and 0.17\,eV for $\varepsilon_{\rm env}=1$, 2, 3, 4, and 4.5, compared with 0.22\,eV measured for
hBN encapsulation~\cite{S:Goryca19}. $\varepsilon_{\rm env}=4.5$ thus corresponds to the measured dielectric
environment of hBN encapsulation. Since our binding energy there is 21\,\% below experiment, this case slightly overestimates the
screening; the binding-matched value $\varepsilon_{\rm env}\approx3.5$ lies between our results for $\varepsilon_{\rm env}=3$ and 4.
$\varepsilon_{\rm env}\approx2.5$ corresponds to a SiO$_2$ substrate with vacuum above.

\subsection*{S2.3. Stress test: scaled kernel}

The scaled kernel $W(Q)=2\pi e^2/[\varepsilon_{\rm env}Q(1+r_0Q)]$ also screens the
short-range interaction. It coincides with the standard kernel at $\varepsilon_{\rm env}=1$ but reduces the A-exciton binding
to 0.23, 0.13, and 0.09\,eV for $\varepsilon_{\rm env}=2$, 3, and 4; the last two lie well below the binding in any common dielectric environment. Table~\ref{S:tab:scaled}
lists the results. The C resonance then moves back toward its IPA position (absorption maximum at $E_g+0.89$, 1.02, and 1.23\,eV),
and the injection current is dominated by the features near $E_g+1.2$--1.3\,eV, which carry the IPA sign. The peak
unpolarized injection current is 1.9, 1.7, and 1.6 times (1.4, 1.2, and 1.1 times for $\eta=25$\,meV) its suspended
value, and it exceeds the residual shift and ballistic currents by factors 50--57 and 30--83. The largest ballistic
lobe is now the negative one above the C resonance. With the CrBr$_3$ exchange (Sec.~S10) the peak is 0.75,
0.74, and 0.73 times the $\Delta=30$\,meV value.

\begin{table*}[tp]
\caption{Stress test with the scaled kernel ($6v\times8c$, HSE-corrected bands, $\mm\parallel x$, $\Delta=30$\,meV, $\tau=30$\,fs;
\units, positions in eV relative to $E_g$; $\eta=50$\,meV unless noted). $E_b$: A-exciton binding energy (eV); ``abs.'': absorption maximum; last
column: peak ratio of the unpolarized injection current with the CrBr$_3$ exchange and with $\Delta=30$\,meV.}
\label{S:tab:scaled}
\begin{ruledtabular}
\begin{tabular}{cccccccc}
$\varepsilon_{\rm env}$ & $E_b$ & abs. & inj.\ unpol.\ ($\eta=50$) & inj.\ unpol.\ ($\eta=25$) & ballistic $\sigma^{y;yy}$ &
shift $\sigma^{y;yy}$ & CrBr$_3$/$\Delta$ \\
\hline
2 & 0.23 & $+0.89$ & $+22.8$ ($+1.17$) & $+36.4$ ($+1.20$) & $-118$ ($+1.28$) & $+27.0$ ($+0.87$) & 0.75 \\
3 & 0.13 & $+1.02$ & $+20.1$ ($+1.25$) & $+30.7$ ($+1.26$) & $-101$ ($+1.42$) & $+21.1$ ($+1.01$) & 0.74 \\
4 & 0.09 & $+1.23$ & $+18.7$ ($+1.28$) & $+29.5$ ($+1.28$) & $-82$ ($+1.50$) & $+17.6$ ($+1.08$) & 0.73 \\
\end{tabular}
\end{ruledtabular}
\end{table*}

\subsection*{S2.4. Solver}

The kernel is applied matrix-free (validated against a dense reference implementation at $n_k=6$ to
$10^{-15}$). In the $6v\times8c$ basis we never form the BSE matrix. The polarization $P(\omega)=(H_{\rm BSE}-\hbar\omega\mp
i\eta)^{-1}\mathbf r^*$ of main-text Eq.~(2) is obtained for all $\omega$ at once from a Lanczos recursion with full
reorthogonalization started from the optical vector $\mathbf r^*$, which includes the whole exciton spectrum. The recursion
is stopped when the largest relative residual over the frequency window falls below $10^{-9}$ (2400 steps at $n_k=72$), and the currents
are evaluated directly in the Krylov space. In the $2v\times2c$ basis this resolvent reproduces the dense
diagonalization (20\,735 of the 20\,736 states, LAPACK \texttt{zheevr}) to a relative accuracy of $10^{-5}$ for the injection,
ballistic, and shift currents; a random U(1) gauge transformation of the Bloch states changes the dense spectrum by
$\le2\times10^{-15}$\,eV. The eigenstate analyses (Secs.~S5 and S6) need individual
eigenstates of the $6v\times8c$ basis. We compute all states up to $E_g+0.6$\,eV (1925 states for
$\varepsilon_{\rm env}=1$ and 1340 for 4.5; 2329 states up to $E_g+0.57$\,eV for pristine MoS$_2$) by Chebyshev-filtered
subspace iteration with locking~\cite{S:Zhou06}, applied to blocks of vectors and started from the dense $2v\times2c$
eigenvectors, to residuals $\|H_{\rm BSE}A^N-\Omega_NA^N\|\le10^{-10}$\,eV for bound and $10^{-8}$\,eV for continuum states.
At $n_k=9$ this reproduces the dense diagonalization of the $6v\times8c$ basis to $10^{-14}$\,eV in the energies and
$10^{-11}$\,eV\,\AA{} in $\langle N|\Vt|N\rangle$. For (nearly) degenerate pairs of states, whose individual values depend
on the basis chosen within the pair, we report the larger of $|\langle N|\Vt|N\rangle|$ and the largest eigenvalue of a
Cartesian component of $\Vt$ projected on the pair. The truncated windows
keep the lowest 3000 states of the $2v\times2c$ basis, which cover $\hbar\omega<E_g+0.57$\,eV at $\varepsilon_{\rm env}=1$. The valley analysis
(Sec.~S8) splits the Lanczos currents of the $6v\times8c$ basis into the two valleys. IPA references use unit
amplitudes in the same basis and mesh and pass through the same current code.

\subsection*{S2.5. Band window}

\begin{figure*}[tp]
\centering
\includegraphics[width=\textwidth]{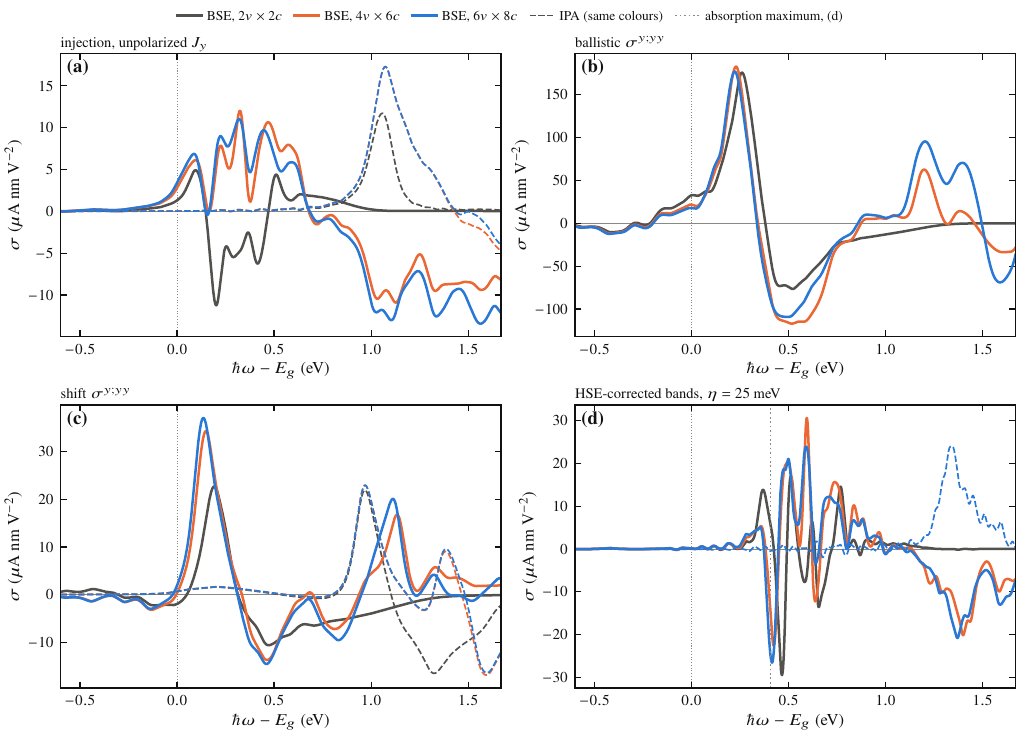}
\caption{Band-window convergence ($n_k=72$, full spectrum, $\mm\parallel x$, $\Delta=30$\,meV, $\tau=30$\,fs,
$\tau$-proportional currents). (a)--(c) PBEsol bands, $\varepsilon_{\rm env}=1$, $\eta=50$\,meV: unpolarized injection,
ballistic, and shift currents in the $2v\times2c$, $4v\times6c$, and $6v\times8c$ bases (solid: BSE; dashed: IPA in the same
basis). (d) HSE-corrected bands, $\eta=25$\,meV: unpolarized injection current; the dotted line marks the absorption maximum
(C exciton).}
\label{S:fig:window}
\end{figure*}

Table~\ref{S:tab:window} and Fig.~\ref{S:fig:window} compare the $2v\times2c$, $4v\times6c$, and
$6v\times8c$ bases. The A and B excitons barely change (bright A $1s$ by 6\,meV). Near the C exciton, transitions into the
third to sixth conduction bands add features of the IPA sign 0.1--0.4\,eV above the C resonance, so that the dominant
lobe of the unpolarized injection current changes sign for $\eta=50$\,meV; the C exciton itself keeps the negative lobe
of the $2v\times2c$ basis, which dominates for $\eta=25$\,meV [Fig.~\ref{S:fig:window}(d)]. The IPA injection peak grows by a
factor of 1.5, from 11.7 to 17.3\units, close to the all-band value of the same model (about 16\units{} with the
HSE-corrected bands), and the excitonic shift peak by a factor 1.6, whereas the IPA shift current changes by 5\,\%. From $4v\times6c$ to $6v\times8c$ the peak currents near the C
resonance change by at most 20\,\%, whereas the negative injection lobe at $\hbar\omega-E_g>1$\,eV still grows by up to
40\,\%; we therefore search the peaks in the band-nesting region, from 0.3\,eV below to 0.5\,eV above the absorption maximum.

\subsection*{S2.6. $\tau$-proportional currents}

With several bands per spin--orbit pair, the coherence weight $w(D)$ of
main-text Eq.~(3) also enters for bands split by $D\gg\hbar/\tau$. These terms decay as $1/\tau$ in $\sigma/\tau$ and thus
give a $\tau$-independent current: the velocity-gauge part of the shift current carried by interband coherences between
different pairs, which is incomplete in any finite band window. We therefore write $\sigma(\tau)=a\tau+b$, obtain
$a$ from $\tau=30$ and 100\,fs, and quote $a\tau$ at $\tau=30$\,fs as the injection and ballistic currents; the shift current
is computed separately (Sec.~S2.7). In the $2v\times2c$ basis this changes the currents by less than 3\,\%.

The $\tau$-independent part also carries the residual symmetry error of our currents. The velocity matrix elements $v_{cc'}$ and
$v_{v'v}$ in $\tilde v_C$ and $\tilde v_V$ (Sec.~S3) are those of $U^\dagger(\partial_\kk H)U$, with the Bloch sum of the
Wannier model over lattice vectors only, which omits
the term $-i[\mathcal A^{W},H]$ of the band velocity, with $\mathcal A^{W}$ the Wannier-gauge Berry
connection~\cite{S:WYSV06}; the interband positions $\mathbf r_{vc}$ include it. The omitted term vanishes between degenerate
bands, so it leaves their contribution to the $\tau$-proportional currents unchanged. It does not vanish between split
bands, where it breaks $C_3$ and the mirror, and through the coherences of split bands that a finite-$\tau$ slope still
samples it changes the $\tau$-proportional currents slightly. In the IPA ($\mm\parallel x$, $n_k=24$, $\eta=50$\,meV) the complete velocity reduces the
largest mirror-forbidden component from $1.2\times10^{-3}$ of the allowed ones (raw currents at $\tau=30$\,fs) to
$5\times10^{-13}$ at every $\tau$ and changes the $\tau$-proportional injection current by $1.3\times10^{-4}$. In the BSE
the raw $\tau=30$\,fs currents violate $C_3$ and the mirror at the 1\,\% level, and the $\tau$-proportional currents at a
few $10^{-4}$ (Sec.~S7.6). We therefore repeated the BSE calculations for the suspended layer, hBN encapsulation, and
pristine MoS$_2$ ($6v\times8c$, $n_k=72$, $\tau=10$, 30, 100, and 300\,fs) with the complete velocity. The peaks of the
$\tau$-proportional currents change by less than $10^{-4}$ (relative), and the residual even currents for unpolarized
light by about 0.02\units{} (0.636 to 0.658\units{} for hBN). The forbidden components drop to a few $10^{-8}$ with the HSE-corrected
bands, whose $\kk$-dependent correction is itself symmetric only to $10^{-8}$\,eV, and to $10^{-10}$ for pristine
MoS$_2$ (PBEsol bands); the unpolarized ballistic current of pristine MoS$_2$, which $C_3$ forbids, drops from 0.02 to below
$10^{-6}$\units{} (the unpolarized shift current there is about $2\times10^{-4}$\units, $5\times10^{-6}$ of the shift peak). Table~\ref{S:tab:tau} and the slope comparisons of Sec.~S5 use these runs; all other values come from the runs with the
lattice-gauge velocity.

The extraction is not unique, because coherences with $D\sim\hbar/\tau$ make $\sigma(\tau)$ deviate from $a\tau+b$.
Table~\ref{S:tab:tau} compares slopes from different pairs of relaxation times (BSE with the complete velocity). The
slopes from 30--100 and 100--300\,fs agree to within 2.3\,\% for the injection peaks and 0.2\,\% for the ballistic peaks;
the residual even currents for unpolarized light change by at most 0.12\units, and the ratio of the hBN to the suspended
injection peak is 1.69 and 1.66. The slope from 10 and 30\,fs is the outlier: it still contains coherences with
$D\sim\hbar/\tau$ and changes the injection peaks by up to 15\,\% (hBN). In the IPA ($n_k=24$) the slopes from 10--30,
30--100, and 100--300\,fs give a peak unpolarized injection current of 20.9, 17.24, and 17.09\units.

\begin{table*}[tp]
\caption{Dependence of the $\tau$-proportional currents ($\times30$\,fs, \units) on the pair of relaxation times used for the
slope $a$, and the raw currents at $\tau=30$\,fs ($6v\times8c$, $n_k=72$, full spectrum, HSE-corrected bands, complete
velocity, $\mm\parallel x$, $\Delta=30$\,meV; peaks in the band-nesting region). ``Even unpol.'' is the largest
unpolarized ballistic current in that region. With the lattice-gauge velocity of the production runs the values in the
first column agree to $10^{-4}$ (relative, peaks) and about 0.02\units{} (even unpol.).}
\label{S:tab:tau}
\begin{ruledtabular}
\begin{tabular}{lccccc}
quantity & 30, 100\,fs (used) & 100, 300\,fs & 10, 100\,fs & 10, 30\,fs & raw, 30\,fs \\
\hline
unpolarized injection, $\varepsilon_{\rm env}=1$, $\eta=50$\,meV & $+12.02$ & $+12.08$ & $+12.00$ & $+11.95$ & $+11.62$ \\
unpolarized injection, $\varepsilon_{\rm env}=1$, $\eta=25$\,meV & $-26.57$ & $-27.01$ & $-26.13$ & $-24.61$ & $-30.59$ \\
unpolarized injection, $\varepsilon_{\rm env}=4.5$, $\eta=50$\,meV & $+20.26$ & $+19.99$ & $+20.89$ & $+23.15$ & $+20.55$ \\
unpolarized injection, $\varepsilon_{\rm env}=4.5$, $\eta=25$\,meV & $+38.05$ & $+37.18$ & $+39.29$ & $+43.73$ & $+39.17$ \\
ballistic $\sigma^{y;yy}$, $\varepsilon_{\rm env}=1$, $\eta=50$\,meV & 203.4 & 203.4 & 203.2 & 202.6 & 213.2 \\
ballistic $\sigma^{y;yy}$, $\varepsilon_{\rm env}=4.5$, $\eta=50$\,meV & 111.2 & 111.1 & 111.0 & 110.4 & 121.7 \\
even unpol., $\varepsilon_{\rm env}=1$, $\eta=50$\,meV & 0.56 & 0.50 & 0.56 & 0.65 & 0.57 \\
even unpol., $\varepsilon_{\rm env}=4.5$, $\eta=50$\,meV & 0.66 & 0.78 & 0.72 & 0.93 & 0.78 \\
\end{tabular}
\end{ruledtabular}
\end{table*}

\subsection*{S2.7. Shift current}

The excitonic shift current uses the covariant derivative of the interband positions with
Wannier-interpolated parallel transport. With more than one pair per window, the transport is taken within each
spin--orbit pair of valence and of conduction bands [U(2) blocks], which for $2v\times2c$ is the usual U(2) transport of
the window. In the IPA limit this reproduces the exact Sipe--Shkrebtii shift current~\cite{S:SS00} of the same model to
10--17\,\%, whereas a single U($N$) transport over a wide window does not. We use the convention
$J=\sigma EE^*+{\rm c.c.}$ with $q=-e$ for all currents (Sec.~S12); for the shift current this convention was
checked against a direct time-domain solution of the IPA equations of motion. In the two-band model of Sec.~S9.4,
implemented as a two-orbital honeycomb lattice, the IPA shift current of the code equals $-e$ times the pair generation rate
times the shift vector, evaluated independently, to 0.8\,\% ($n_k=144$; the difference decreases as $n_k^{-2}$), and the
$\tau$-proportional current of one valley equals $-e\tau$ times the generation rate times the velocity difference to $10^{-13}$; the
BSE currents agree with an independent dense solver to $5\times10^{-8}$.

\subsection*{S2.8. Band structures and parameters}

The screening scans and the CrBr$_3$ calculations use the HSE-corrected
bands (Sec.~S1.5); the $\Delta$ and $\mm$-direction scans and the valley analysis
(Sec.~S8) use the PBEsol bands, and the $n_k$ scan uses both. We use $\eta=50$\,meV (25\,meV as a check) and $\tau=10$, 30, and 100\,fs, and
quote the $\tau$-proportional currents at $\tau=30$\,fs.

\subsection*{S2.9. Convergence}

Table~\ref{S:tab:conv} compares $n_k=72$ and 99 in the $6v\times8c$ basis (full spectrum,
Lanczos resolvent with 470\,448 pair states at $n_k=99$) for the suspended layer with PBEsol and HSE-corrected bands and for
hBN encapsulation. From $n_k=72$ to 99 the bright A $1s$ exciton moves by 4.5\,meV (1.4\,meV for hBN). For $\eta=50$\,meV the
injection and shift peaks change by at most 1\,\% and the ballistic peak by at most 6\,\%. For $\eta=25$\,meV, where the
continuum is less smoothed, the shift current changes by at most 3\,\%, the injection features by up to 12\,\%, and the
ballistic peak by 10--31\,\%; the ballistic currents quoted for $\eta=25$\,meV are converged only to this level. For the
suspended layer at $\eta=25$\,meV the C-exciton lobe of the injection current and the feature 0.18\,eV above it are nearly equal,
so the larger of the two changes from the lobe at $n_k=72$ to the feature at $n_k=99$. The lower part of the table gives the
$2v\times2c$ basis (lowest states only, PBEsol bands); $n_k=24$ is not converged.

\begin{table*}[tp]
\caption{Convergence with the $\kk$ mesh ($\mm\parallel x$, $\Delta=30$\,meV, $\tau=30$\,fs; \units, positions relative to
$E_g$ in eV in parentheses; A $1s$: absolute energy of the bright A $1s$ exciton in eV). Upper part: $6v\times8c$ basis, full
spectrum, $\tau$-proportional currents, peaks in the band-nesting region as in Table~\ref{S:tab:full}. For the suspended layer
with HSE-corrected bands and $\eta=25$\,meV the injection column gives the C-exciton lobe and the feature above it. Lower part:
$2v\times2c$ basis, PBEsol bands, $\varepsilon_{\rm env}=1$, the given number of lowest states, peaks for
$\hbar\omega<E_g+0.5$\,eV.}
\label{S:tab:conv}
\begin{ruledtabular}
\begin{tabular}{lcccccc}
$6v\times8c$ & $\eta$ (meV) & $n_k$ & A $1s$ & injection, unpol. & ballistic $\sigma^{y;yy}$ & shift $\sigma^{y;yy}$ \\
\hline
PBEsol, $\varepsilon_{\rm env}=1$ & 50 & 72 & 1.149 & $+11.0$ ($+0.32$) & 177 ($+0.22$) & $+37.0$ ($+0.14$) \\
 & 50 & 99 & 1.145 & $+11.0$ ($+0.32$) & 179 ($+0.22$) & $+37.3$ ($+0.13$) \\
 & 25 & 72 & & $+25.1$ ($+0.22$) & 241 ($+0.22$) & $+58.0$ ($+0.13$) \\
 & 25 & 99 & & $+25.8$ ($+0.21$) & 275 ($+0.21$) & $+59.2$ ($+0.13$) \\
HSE-corr., $\varepsilon_{\rm env}=1$ & 50 & 72 & 1.162 & $+12.0$ ($+0.58$) & 203 ($+0.47$) & $+39.0$ ($+0.40$) \\
 & 50 & 99 & 1.157 & $+12.1$ ($+0.58$) & 192 ($+0.47$) & $+39.0$ ($+0.40$) \\
 & 25 & 72 & & $-26.6$ ($+0.41$), $+23.9$ ($+0.59$) & 329 ($+0.47$) & $+65.2$ ($+0.40$) \\
 & 25 & 99 & & $-25.5$ ($+0.41$), $+26.7$ ($+0.59$) & 226 ($+0.47$) & $+63.7$ ($+0.39$) \\
HSE-corr., $\varepsilon_{\rm env}=4.5$ & 50 & 72 & 1.556 & $+20.3$ ($+1.23$) & 111 ($+0.92$) & $+33.9$ ($+0.88$) \\
 & 50 & 99 & 1.554 & $+20.1$ ($+1.22$) & 111 ($+0.92$) & $+34.0$ ($+0.88$) \\
 & 25 & 72 & & $+38.0$ ($+1.24$) & 193 ($+0.92$) & $+55.6$ ($+0.87$) \\
 & 25 & 99 & & $+37.6$ ($+1.24$) & 174 ($+0.92$) & $+54.8$ ($+0.87$) \\
\end{tabular}
\end{ruledtabular}
\begin{ruledtabular}
\begin{tabular}{ccccccc}
$2v\times2c$, $n_k$ & states & $\eta$ (meV) & A $1s$ & injection, unpol. & ballistic $\sigma^{y;yy}$ & shift $\sigma^{y;yy}$ \\
\hline
24 & 1152 & 50 & 1.168 & $-8.4$ ($+0.22$) & 143 ($+0.27$) & $+22.3$ ($+0.21$) \\
72 & 3000 & 50 & 1.156 & $-11.3$ ($+0.20$) & 172 ($+0.26$) & $+22.75$ ($+0.19$) \\
99 & 5600 & 50 & 1.151 & $-11.1$ ($+0.20$) & 175 ($+0.26$) & $+22.73$ ($+0.19$) \\
24 & 1152 & 25 & & $-17.1$ & 232 & $+39.1$ \\
72 & 3000 & 25 & & $-31.8$ & 310 & $+36.73$ \\
99 & 5600 & 25 & & $-28.2$ & 327 & $+36.72$ \\
\end{tabular}
\end{ruledtabular}
\end{table*}

\begin{table*}[tp]
\caption{Convergence with the band window ($n_k=72$, full spectrum, $\mm\parallel x$, $\tau=30$\,fs; $\tau$-proportional
currents in \units, positions in eV relative to $E_g$, peaks in the band-nesting region; shift current in the convention of
Sec.~S12). Upper part: PBEsol bands, $\varepsilon_{\rm env}=1$, $\eta=50$\,meV. ``at C'': unpolarized injection
at the absorption maximum. Lower part: HSE-corrected bands, $4v\times6c\to6v\times8c$, $\eta=50$ (25)\,meV; positive values
are unsigned.}
\label{S:tab:window}
\begin{ruledtabular}
\begin{tabular}{lcccccc}
basis & A $1s$ (eV) & inj.\ unpol. & at C & ballistic $\sigma^{y;yy}$ & shift $\sigma^{y;yy}$ & IPA: inj.\ unpol., shift \\
\hline
$2v\times2c$ & 1.156 & $-11.2$ ($+0.20$) & $-11.2$ & 176 ($+0.26$) & $+22.7$ ($+0.19$) & 11.7, 21.9 \\
$4v\times6c$ & 1.151 & $+12.0$ ($+0.32$) & $+7.8$ & 183 ($+0.23$) & $+34.2$ ($+0.15$) & 17.3, 22.9 \\
$6v\times8c$ & 1.149 & $+11.0$ ($+0.32$) & $+9.0$ & 177 ($+0.22$) & $+37.0$ ($+0.14$) & 17.3, 22.9 \\
\end{tabular}
\end{ruledtabular}
\begin{ruledtabular}
\begin{tabular}{lccc}
HSE-corrected bands, $4v\times6c\to6v\times8c$ & inj.\ unpol. & ballistic $\sigma^{y;yy}$ & shift $\sigma^{y;yy}$ \\
\hline
$\Delta=30$\,meV, $\varepsilon_{\rm env}=1$ & $12.5\to12.0$ ($30.7\to-26.6$) & $213\to203$ ($381\to329$) & $36.4\to39.0$ ($61.6\to65.2$) \\
$\Delta=30$\,meV, $\varepsilon_{\rm env}=4.5$ & $21.8\to20.3$ ($37.1\to38.0$) & $105^{a}\to111$ ($195\to193$) & $31.4\to33.9$ ($51.4\to55.6$) \\
CrBr$_3$, $\varepsilon_{\rm env}=1$ & $17.2\to14.9$ ($-51.1\to-60.4$) & $207\to197$ ($364\to314$) & $36.3\to39.0$ ($61.4\to65.2$) \\
CrBr$_3$, $\varepsilon_{\rm env}=4.5$ & $16.3\to14.4$ ($-40.2\to-44.4$) & $104^{a}\to109$ ($188\to185$) & $31.3\to33.8$ ($51.5\to56.1$) \\
\end{tabular}
\end{ruledtabular}
\begin{flushleft}
\footnotesize ${}^{a}$\,C peak; in $4v\times6c$ the largest ballistic lobe in the band-nesting region is the negative one at
$E_g+1.3$\,eV ($-127$; $-104$ in $6v\times8c$).
\end{flushleft}
\end{table*}

\section*{S3. Derivation of the $\tau$-proportional currents}
\label{S:sec:derivation}

This section derives the $\tau$-proportional currents from the semiconductor Bloch equations at
second order in the optical field.

\subsection*{S3.1. Equations of motion}
We use the one-body density matrix $\rho_{nm}(\kk)=\langle c^\dagger_{m\kk}c_{n\kk}\rangle$ in the band basis of
$H_0(\kk)$, including the exchange field. In the ground state, $\rho^{(0)}_{vv'}=\delta_{vv'}$ and all other elements vanish.
Light couples in the length gauge, $H'(t)=-q\,\EE(t)\cdot\hat\rr$ with $q=-e$ and $\EE(t)=\EE e^{-i\omega t}+{\rm c.c.}$
The density matrix obeys the semiconductor Bloch equations~\cite{S:HaugKoch} at the screened time-dependent Hartree--Fock
level,
\begin{equation}
 i\hbar\,\partial_t\rho=\big[H_0+\Sigma[\delta\rho]+H'(t),\,\rho\big]-i\hbar\,\Gamma[\rho],
 \label{S:eq:sbe}
\end{equation}
where $\Sigma$ contains the statically screened direct interaction $W$ and the bare exchange interaction $\bar v$. Linearized
around $\rho^{(0)}$, Eq.~\eqref{S:eq:sbe} is equivalent to the Bethe--Salpeter equation (BSE) with kernel
$K=-K^{\rm d}+K^{\rm x}$, where $K^{\rm d}$ comes from $W$ and $K^{\rm x}$ from $\bar v$. The
phenomenological damping $\Gamma$ lets the interband coherences $\rho_{cv}$ decay at the rate $\eta/\hbar$ and relaxes the
intraband elements $\rho_{cc'}$ and $\rho_{vv'}$ to equilibrium at the rate $1/\tau$, a proxy for the momentum relaxation of
the injected carriers. We write
$F_{cv}(\kk)=q\,\EE\cdot\rr_{cv}(\kk)$, $\de=\varepsilon_{c\kk}-\varepsilon_{v\kk}$, and
$\varepsilon_{nn'}=\varepsilon_{n\kk}-\varepsilon_{n'\kk}$. Only the interband part of $\hat\rr$ enters below; its intraband part
generates the shift current, which we compute separately in the exciton-state formalism~\cite{S:Chan21,S:EP24}. We keep the
resonant terms only (rotating-wave and Tamm--Dancoff approximations).

\subsection*{S3.2. First order: excitonic polarization}
With $\rho^{(1)}_{cv}(\kk,t)=P_{vc\kk}e^{-i\omega t}$, the $cv$ element of Eq.~\eqref{S:eq:sbe} gives
$(\hbar\omega+i\eta)P=H_{\rm BSE}P-F$, with $H_{\rm BSE}=\de+K$ acting in the pair space $(v,c,\kk)$:
\begin{equation}
 \big(H_{\rm BSE}-\hbar\omega-i\eta\big)P=F .
 \label{S:eq:first}
\end{equation}
With the eigenpairs $H_{\rm BSE}A^N=\Omega_NA^N$ and $\langle A^N|F\rangle=q\,\EE\cdot\XX^*_N$,
\begin{equation}
 P_{vc\kk}=q\sum_N\frac{A^N_{vc\kk}\,\EE\cdot\XX^*_N}{\Omega_N-\hbar\omega-i\eta},\qquad
 \XX_N=\sum_{vc\kk}A^N_{vc\kk}\,\rr_{vc}(\kk),
 \label{S:eq:P}
\end{equation}
which is Eq.~(2) of the main text. We define the total off-diagonal field $G$ acting on the pair at $\kk$, the external field
plus the Coulomb field of all other pairs. Rearranging Eq.~\eqref{S:eq:first} and using that $\de$ is diagonal in $(v,c,\kk)$,
\begin{equation}
 G_{cv}(\kk)\equiv-F_{cv}(\kk)+(KP)_{vc\kk}=\big(\hbar\omega+i\eta-\varepsilon_{c\kk}+\varepsilon_{v\kk}\big)P_{vc\kk}.
 \label{S:eq:G}
\end{equation}

\subsection*{S3.3. Second order: dc carrier densities}
The conduction block of Eq.~\eqref{S:eq:sbe} at second order reads
\begin{equation}
\begin{split}
 i\hbar\,\partial_t\rho_{cc'}={}&\varepsilon_{cc'}\rho_{cc'}+\big[\Sigma[\rho^{(2)}],\rho^{(0)}\big]_{cc'}\\
 &+\big[H'+\Sigma[\rho^{(1)}],\,\rho^{(1)}\big]_{cc'}-\frac{i\hbar}{\tau}\rho_{cc'} .
\end{split}
\end{equation}
The second term vanishes because $\rho^{(0)}$ has no elements in the conduction rows or columns. The first-order field
$H'+\Sigma[\rho^{(1)}]$ has the resonant component $G_{cv}e^{-i\omega t}$. Keeping the dc products,
\begin{equation}
\begin{split}
 S_{cc'}&=\sum_v\Big[G_{cv}P^*_{vc'}-P_{vc}G^*_{c'v}\Big]\\
 &=\sum_v\big(2i\eta-\varepsilon_{cc'}\big)P_{vc\kk}P^*_{vc'\kk},
\end{split}
 \label{S:eq:S}
\end{equation}
where the second equality follows from Eq.~\eqref{S:eq:G}: $\hbar\omega$, $\varepsilon_v$, and the kernel drop out. The
electron--hole interaction therefore enters the dc densities only through the excitonic polarization. The steady state
of $0=\varepsilon_{cc'}\rho_{cc'}+S_{cc'}-i\hbar\rho_{cc'}/\tau$ is
\begin{equation}
\begin{gathered}
 \rho^{(2)}_{cc'}(\kk)=\frac{2\eta\tau}{\hbar}\,w(\varepsilon_{cc'})\sum_vP_{vc\kk}P^*_{vc'\kk},\\
 w(D)=\frac{1+iD/2\eta}{1+iD\tau/\hbar},
\end{gathered}
 \label{S:eq:rho}
\end{equation}
and in the same way
\begin{equation*}
 \delta\rho^{(2)}_{vv'}(\kk)=-\frac{2\eta\tau}{\hbar}\,w(\varepsilon_{vv'})\sum_cP^*_{vc\kk}P_{v'c\kk}.
\end{equation*}
For populations $w=1$,
and the pair generation rate is $\Gamma_{vc\kk}=(2\eta/\hbar)|P_{vc\kk}|^2$. For coherences between bands split by
$|D|\gg\hbar/\tau,2\eta$, $w\to\hbar/2\eta\tau$ and the coherence does not grow with $\tau$.

\subsection*{S3.4. Current}
With $J^\mu=\frac{q}{N_kA_c}\sum_\kk\Tr[v^\mu\rho^{(2)}(\kk)]$,
\begin{equation}
\begin{gathered}
 J^\mu=\tau\,\frac{2\eta}{\hbar}\,\frac{q}{N_kA_c}\sum_\kk P^\dagger_\kk\,\Vt^\mu(\kk)\,P_\kk,\\
 \Vt^\mu=\tilde v^\mu_C\otimes\mathbb 1-\mathbb 1\otimes\big(\tilde v^\mu_V\big)^{T},
\end{gathered}
 \label{S:eq:J}
\end{equation}
with $(\tilde v_C)_{cc'}=v_{cc'}\,w(\varepsilon_{c'}-\varepsilon_c)$ and $(\tilde v_V)_{v'v}=v_{v'v}\,w(\varepsilon_v-\varepsilon_{v'})$.
$\Vt$ is Hermitian because $w(-D)=w(D)^*$. This is Eq.~(3) of the main text. We define
$J^\mu=\sigma^{\mu;\nu\lambda}E^\nu E^{\lambda*}+{\rm c.c.}$ Keeping only the populations, Eq.~\eqref{S:eq:J} takes the Boltzmann form
\begin{equation}
\begin{gathered}
 J^\mu=\frac{q\tau}{N_kA_c}\sum_{vc\kk}\Gamma_{vc\kk}\,\big[v^\mu_c(\kk)-v^\mu_v(\kk)\big],\\
 \Gamma_{vc\kk}=\frac{2\eta}{\hbar}|P_{vc\kk}|^2 .
\end{gathered}
 \label{S:eq:boltz}
\end{equation}

\subsection*{S3.5. Independent-particle limit}
For $K=0$ every eigenvector is a single transition, $P_{vc\kk}=F_{cv}/(\de-\hbar\omega-i\eta)$, and
$\Gamma_{vc\kk}=(2\pi/\hbar)|F_{cv}|^2L_\eta(\hbar\omega-\de)$ with $L_\eta(x)=(\eta/\pi)/(x^2+\eta^2)$. Equation~\eqref{S:eq:J}
becomes
\begin{equation}
\begin{split}
 \sigma^{\mu;\nu\lambda}={}&\tau\,\frac{\pi e^3}{\hbar}\int\!\frac{d^2k}{(2\pi)^2}\sum_{vc}\big(v^\mu_v-v^\mu_c\big)\\
 &\times\mathrm{Re}\big[r^\nu_{vc}r^\lambda_{cv}\big]\,L_\eta(\hbar\omega-\varepsilon_{cv})
\end{split}
\end{equation}
plus the intraband coherences, i.e., Eq.~(74) of Ref.~\cite{S:WY21} with a broadened $\delta$ function. With unit amplitudes our
implementation reproduces an independent IPA code to $3\times10^{-5}$.

\section*{S4. Time reversal: injection and ballistic currents}
\label{S:sec:tr}

Time reversal $\Theta$ maps $H_0(\mm)$ to $H_0(-\mm)$, leaves $\hat\rr$ and a linearly polarized $\EE$ invariant, and reverses
$\mathbf v$. Applied to Eq.~\eqref{S:eq:sbe} together with $t\to-t$, it also turns decay into growth,
$(\eta,\tau)\to(-\eta,-\tau)$. The steady state for $(-\mm,-\eta,-\tau)$ is therefore the time-reversed steady state for
$(\mm,\eta,\tau)$. In Eqs.~\eqref{S:eq:P}--\eqref{S:eq:J} the prefactor $\eta\tau$ is invariant, $P$ becomes the solution with
$+i\eta$, and $w\to w^*$. We call this the advanced solution. Since the current is odd under $\Theta$,
\begin{equation}
 J_\rret(-\mm)=-J_\radv(\mm),
 \label{S:eq:TR}
\end{equation}
and one calculation gives both parts,
\begin{equation}
\begin{aligned}
 J_{\rm inj}&=\tfrac12\big(J_\rret+J_\radv\big)\quad(\text{odd in }\mm),\\
 J_{\rm ball}&=\tfrac12\big(J_\rret-J_\radv\big)\quad(\text{even in }\mm),
\end{aligned}
\end{equation}
with conductivities $\sigma_{\rm inj}$ and $\sigma_{\rm ball}$. An explicit $-\mm$ calculation reproduces Eq.~\eqref{S:eq:TR}
to $10^{-12}$, and the injection current of the pristine layer vanishes to $5\times10^{-12}$\units{} (Sec.~S7).

\subsection*{S4.1. Exciton basis}

Write $P_\kk=\sum_NA^N_\kk c_N$ with $c_N=a_N/(x_N-i\eta)$, $a_N=q\,\EE\cdot\XX^*_N$,
$x_N=\Omega_N-\hbar\omega$, and $d_N=x_N^2+\eta^2$. For $w=1$,
\begin{align}
 J_{\rm inj}&=\tau\,\frac{2\eta}{\hbar}\,\frac{q}{N_kA_c}\sum_{NM}a^*_Na_M\Vt_{NM}\,\frac{x_Nx_M+\eta^2}{d_Nd_M},
 \label{S:eq:inj}\\
 J_{\rm ball}&=\tau\,\frac{2\eta}{\hbar}\,\frac{q}{N_kA_c}\;i\eta\sum_{NM}a^*_Na_M\Vt_{NM}\,\frac{\Omega_N-\Omega_M}{d_Nd_M},
 \label{S:eq:ball}
\end{align}
with $\Vt_{NM}=\sum_\kk A^{N\dagger}_\kk\Vt(\kk)A^M_\kk$. All diagonal terms $N=M$, which correspond to the golden-rule creation
of individual excitons, enter the injection current only. The ballistic current requires pairs of nondegenerate excitons coupled by $\Vt$: it is an interference effect. Each
pair contributes with a weight set by both detunings. It is largest when both excitons lie within $\sim\eta$ of
$\hbar\omega$, but a resonant exciton ($x_N=0$) combined with a detuned one ($|x_M|\gg\eta$) still contributes with weight
$1/(\eta|x_M|)$, which is the term that survives at a bound resonance (Sec.~S5). For coherences between split bands, $w\neq1$
and the advanced solution carries $w^*$; Eqs.~\eqref{S:eq:inj} and \eqref{S:eq:ball} then hold up to these terms, which the
finite-$\tau$ calculation includes. In the IPA, $\Vt_{NM}$
vanishes between different $\kk$, and only the intraband coherences between the spin-split bands at the same $\kk$
contribute. They vanish in the pristine layer and stay below 1\,\% of the interacting ballistic current for $\Delta=30$\,meV.

\section*{S5. Bound excitons}
\label{S:sec:bound}

\begin{figure*}[tp]
\centering
\includegraphics[width=\textwidth]{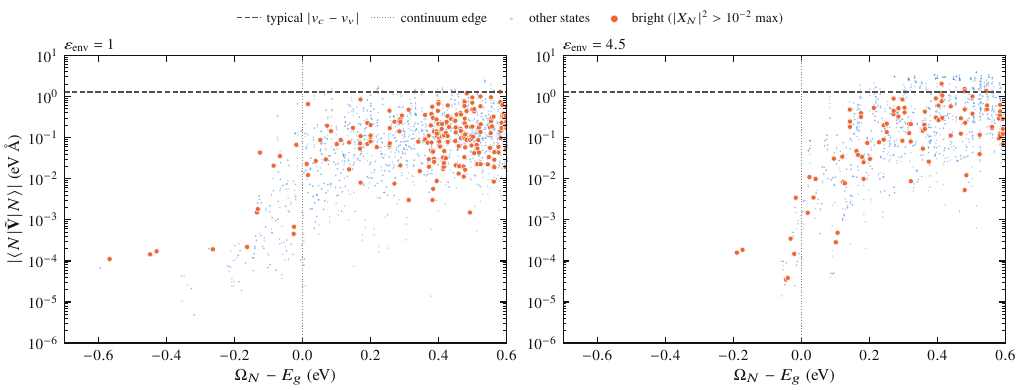}
\caption{Velocity expectation value $|\langle N|\Vt|N\rangle|$ of every BSE eigenstate up to $E_g+0.6$\,eV versus its
energy $\Omega_N$ ($6v\times8c$ basis, $n_k=72$, HSE-corrected bands, $\mm\parallel x$, $\Delta=30$\,meV, $\varepsilon_{\rm
env}=1$ and 4.5; dotted: continuum edge). Orange: bright states (oscillator strength
$|\XX_N|^2$ above 1\,\% of the maximum); blue: all other states. The dashed line marks a typical $|v_c-v_v|$.}
\label{S:fig:vdiag}
\end{figure*}

With the relative coordinate $\RR=\rr_e-\rr_h$, which acts on an envelope $A(\kk)$ as $i\nabla_\kk$ plus Berry connections,
$(i/\hbar)[\de,\RR]=v_c-v_v$, while the direct kernel depends on $\RR$ only, $[W,\RR]=0$. Hence
\begin{equation}
 \Vt\simeq\frac{i}{\hbar}\big[H_{\rm BSE},\RR\big]-\frac{i}{\hbar}\big[K^{\rm x},\RR\big],
\end{equation}
and $\langle N|\Vt|N\rangle=0$ for every normalizable eigenstate, up to the exchange kernel $K^{\rm x}$, band truncation,
and $w\neq1$. Figure~\ref{S:fig:vdiag} shows $|\langle N|\Vt|N\rangle|$ for all states up to $E_g+0.6$\,eV of the
$6v\times8c$ basis (Sec.~S2; 224 bound states for $\varepsilon_{\rm env}=1$ and 44 for 4.5). For the A $1s$
excitons it is $1.1\times10^{-4}$ ($\varepsilon_{\rm env}=1$) and $1.9\times10^{-4}$\,eV\,\AA{} ($\varepsilon_{\rm env}=4.5$); the B
$1s$ excitons give $1.7\times10^{-4}$ at $\varepsilon_{\rm env}=1$ and $3.5\times10^{-4}$\,eV\,\AA{} at $\varepsilon_{\rm env}=4.5$, where
it lies only 0.03\,eV below the continuum edge. Every bound state more than 0.2\,eV below the edge stays below
$2.1\times10^{-4}$\,eV\,\AA. Continuum states up to $E_g+0.6$\,eV have a median of 0.09 ($\varepsilon_{\rm env}=1$) and
0.21\,eV\,\AA{} ($\varepsilon_{\rm env}=4.5$), compared with 1.3\,eV\,\AA{} for a typical $|v_c-v_v|$. Bound states within
$\sim0.1$\,eV of the continuum edge have a median of $4\times10^{-3}$ ($\varepsilon_{\rm env}=1$) and
$1\times10^{-4}$\,eV\,\AA{} ($\varepsilon_{\rm env}=4.5$), and a few reach 0.7\,eV\,\AA{} at $\varepsilon_{\rm env}=1$, which we
attribute to their radius exceeding what the $72\times72$ mesh resolves. In the $2v\times2c$ basis the deeply bound states give
$\le4\times10^{-5}$\,eV\,\AA. The three- to tenfold larger values of the wider window reflect the band-truncation term and
remain $10^{-4}$ of a typical $|v_c-v_v|$; the continuum and near-edge values do not depend on the window.

At a bound resonance, $\hbar\omega=\Omega_N$, the resonant amplitude $c_N=\pm i\,a_N/\eta$ changes sign between the retarded and
advanced solutions, whereas the off-resonant amplitudes $c_M\simeq a_M/(\Omega_M-\Omega_N)$ do not. The terms of
Eq.~\eqref{S:eq:J} are then: $|c_N|^2\Vt_{NN}\sim\eta^{-2}$, which vanishes by the argument above; $c^*_Nc_M\Vt_{NM}+{\rm c.c.}
\sim(\eta\,\Delta\Omega)^{-1}$ with $\Delta\Omega=|\Omega_M-\Omega_N|$, which changes sign and, for $w=1$
(Sec.~S4.1), enters the ballistic current only; and $c^*_Mc_{M'}\Vt_{MM'}\sim(\Delta\Omega)^{-2}$, which is small. This isolated-pole argument is the leading
term; the finite-$\tau$ calculation is its numerical test. At the bright A $1s$ exciton ($\varepsilon_{\rm env}=1$) the
injection current $\sigma^{y;yy}$ is 0.012\units{} with the slope of Sec.~S2.6 ($-0.005$ from $\tau=100$ and 300\,fs, 0.031
from 10 and 30\,fs), of order $10^{-3}$ of its peak at the C resonance, while the ballistic current $\sigma^{y;yy}$
remains finite ($-5.4$\units; the shift current is $-0.15$\units) ($6v\times8c$, full spectrum, HSE-corrected bands,
$\eta=50$\,meV). Under unpolarized light the ballistic and shift currents at the A $1s$ resonance are below 0.01\units, and the
injection part ($-0.025$\units; $-0.060$ and $+0.011$\units{} from the other slopes) is at most $5\times10^{-3}$ of its peak
and changes sign with the extraction; the prediction of the main text therefore refers to linearly polarized light.
There the ballistic current has nearly the hexapolar form of the pristine layer,
$\sigma^{y;xx}\approx-\sigma^{y;yy}\approx\sigma^{x;xy}\approx5.4$\units{} (the remaining mirror allows small deviations), and
the shift current has the same form ($+0.15$\units{} for the suspended layer, $-0.44$\units{} for hBN encapsulation). A
linear polarization at angle $\theta$ to $x$ therefore drives a total even current approximately along
$(\sin2\theta,\cos2\theta)$, with a magnitude nearly independent of $\theta$: 5.58 (suspended) and 4.79\units{} (hBN)
($\eta=50$\,meV, slope from 30 and 100\,fs). A single component can vanish ($J_y$ near $\theta=45^\circ$), but the
orthogonal component then carries the even current. Over all polarization angles and the four $\tau$ slopes the odd
current reaches at most 1.0\,\% (suspended) and 1.4\,\% (hBN) of the even one (1.6 and 2.5\,\% for $\eta=25$\,meV), so the
current measured along the even current keeps its sign on reversing $\mm$ for every linear polarization. In the $2v\times2c$ basis the A $1s$ values of the suspended layer are 0.007 ($\sigma^{y;yy}$),
0.017 (unpolarized), $-4.4$ (ballistic), and $+1.0$\units{} (shift).

\section*{S6. Comparison with golden-rule generation rates}
\label{S:sec:golden}

Dai and Rappe~\cite{S:DR21} computed the excitonic ballistic current from first principles with the Boltzmann form of
Eq.~\eqref{S:eq:boltz}, but with generation rates that differ from $\Gamma_{vc\kk}=(2\eta/\hbar)|P_{vc\kk}|^2$. They found it
smaller than the shift current in monolayer MoS$_2$. Here we evaluate both of their rates with our BSE.

\subsection*{S6.1. Bare-vertex rate}

In the diagrammatic approach of Ref.~\cite{S:DR21} [their Eqs.~(4)--(8)], the total rate
$-(2/\hbar)\,\mathrm{Im}\,\chi$ is computed from a ladder sum, which is the excitonic polarization, and is assigned to $\kk$
through the outer (bare) dipole vertex. In our notation this is
\begin{equation}
 \Gamma^{\rm bare}_{vc\kk}=\frac2\hbar\,\mathrm{Im}\big[F^*_{cv}(\kk)\,P_{vc\kk}\big]
 =\Gamma_{vc\kk}+\frac2\hbar\,\mathrm{Im}\big[(KP)^*_{vc\kk}P_{vc\kk}\big],
 \label{S:eq:bare}
\end{equation}
where the second form follows from Eq.~\eqref{S:eq:first}. The two rates have the same sum over $\kk$ (the last term sums to zero
because $K$ is Hermitian), but $\Gamma^{\rm bare}$ is the local work of the bare field, whereas Eq.~\eqref{S:eq:S} shows that the
carriers are generated by the total field $G$. $\Gamma^{\rm bare}$ can be negative at individual $\kk$ points.

\subsection*{S6.2. Single-exciton golden rule}

The many-body approach of Ref.~\cite{S:DR21} [their Eq.~(11)] uses
\begin{equation}
 \Gamma^{\rm S}_{vc\kk}=\frac{2\pi}{\hbar}\sum_S\big|A^S_{vc\kk}\big|^2\big|F_{cv}(\kk)\big|^2\,\delta(\Omega_S-\hbar\omega).
 \label{S:eq:single}
\end{equation}
In a $\mathcal T$-invariant crystal an exciton $S$ and its partner $\Theta S$ are degenerate, with
$|A^{\Theta S}_{\bar v\bar c,-\kk}|^2=|A^S_{vc\kk}|^2$, where $\bar n$ is the Kramers partner of band $n$. For linear
polarization $|F_{\bar c\bar v}(-\kk)|^2=|F_{cv}(\kk)|^2$, and $v_{\bar n}(-\kk)=-v_n(\kk)$. Hence $\Gamma^{\rm S}$ is
symmetric under $\kk\to-\kk$, and the current of Eq.~\eqref{S:eq:boltz} vanishes. The same holds for any rate that is diagonal
in the exciton index, in agreement with Eqs.~\eqref{S:eq:inj} and \eqref{S:eq:ball}.

\subsection*{S6.3. Numerical comparison}

\begin{figure*}[tp]
\centering
\includegraphics[width=\textwidth]{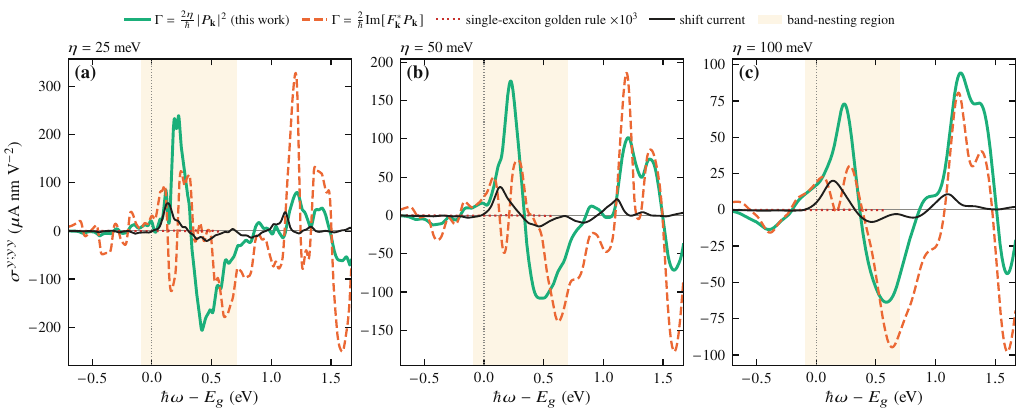}
\caption{Coulomb ballistic current $\sigma^{y;yy}$ of pristine MoS$_2$ ($\varepsilon_{\rm env}=1$, $n_k=72$, $6v\times8c$ basis,
PBEsol bands, $\tau=30$\,fs) from three generation rates fed into Eq.~\eqref{S:eq:boltz}: ours, $(2\eta/\hbar)|P_\kk|^2$; the bare-vertex
rate of Eq.~\eqref{S:eq:bare}; and the single-exciton golden rule of Eq.~\eqref{S:eq:single} (multiplied by $10^3$; eigenstates up
to $E_g+0.57$\,eV). The shift current is shown for reference; shaded: band-nesting region. (a)--(c) Linewidths $\eta=25$, 50,
and 100\,meV.}
\label{S:fig:golden}
\end{figure*}

Figure~\ref{S:fig:golden} compares the three rates for pristine MoS$_2$
($\varepsilon_{\rm env}=1$, $n_k=72$, $6v\times8c$ basis, PBEsol bands, populations only, $\tau=30$\,fs). Our rate and the
bare-vertex rate use the Lanczos polarization (full spectrum); Eq.~\eqref{S:eq:single} uses the 2329 eigenstates below
$E_g+0.57$\,eV (Sec.~S2). With them, Eq.~\eqref{S:eq:single} gives $|\sigma^{y;yy}|\le2\times10^{-3}$\units, zero within
numerical accuracy, as required by symmetry. In the band-nesting region the bare-vertex rate gives 0.75--1.3 times our
ballistic current, with an oscillating line shape and its largest lobe near $E_g+0.6$\,eV, 0.4\,eV above ours
(Table~\ref{S:tab:golden}). With either nonzero rate the Coulomb ballistic current exceeds the shift current, by factors
3.6--4.7 (our rate) and 3.1--4.7 (bare vertex) for $\eta=25$--100\,meV at $\tau=30$\,fs, and by a further factor of 3.3 at the
$\tau=100$\,fs used in Ref.~\cite{S:DR21}. The
choice of generation rate therefore cannot explain why Ref.~\cite{S:DR21} finds the excitonic ballistic current below the shift
current. Because their Eq.~(11) gives no ballistic current in a nonmagnetic crystal, we cannot reproduce the finite many-body currents
of Ref.~\cite{S:DR21} with it. Other differences between the calculations, which may contribute to the smaller ballistic
current in Ref.~\cite{S:DR21}, are the screening (a macroscopic dielectric constant in the diagrammatic approach instead of
two-dimensional Rytova--Keldysh screening) and the $16\times16$ mesh, which resolves the electron--hole continuum only coarsely.

\begin{table*}[tp]
\caption{Peak values of $\sigma^{y;yy}$ (\units; positions relative to $E_g$ in eV) for the three generation rates and the
shift current in the band-nesting region $[E_{\rm abs}-0.3,E_{\rm abs}+0.5]$, $E_{\rm abs}=E_g+0.21$\,eV ($\tau=30$\,fs;
Fig.~\ref{S:fig:golden}).}
\label{S:tab:golden}
\begin{ruledtabular}
\begin{tabular}{cccccc}
$\eta$ (meV) & $(2\eta/\hbar)|P_\kk|^2$ & bare vertex & single exciton & shift & ballistic/shift (ours / bare) \\
\hline
25 & 239 ($+0.22$) & $-179$ ($+0.61$) & $<3\times10^{-3}$ & $+57$ ($+0.13$) & 4.2 / 3.1 \\
50 & 176 ($+0.22$) & $-138$ ($+0.62$) & $<1\times10^{-3}$ & $+37$ ($+0.14$) & 4.7 / 3.7 \\
100 & 73 ($+0.24$) & $-95$ ($+0.64$) & $<1\times10^{-3}$ & $+20$ ($+0.14$) & 3.6 / 4.7 \\
\end{tabular}
\end{ruledtabular}
\end{table*}

\section*{S7. Magnetic symmetry analysis}
\label{S:sec:symmetry}

This section derives the symmetry-allowed components of the injection, ballistic, and shift tensors
for each magnetization direction and checks them numerically.

\subsection*{S7.1. Groups}

Pristine MoS$_2$ has $D_{3h}$ and time reversal. The exchange on the bottom S layer breaks $\sigma_h$ and
$\mathcal T$. With $x$ along the zigzag direction, the vertical mirror $M_x$ ($x\to-x$; $\sigma_v^{(1)}$ in main-text Fig.~1) leaves $m_x$ invariant and reverses
$m_y$ and $m_z$. The remaining magnetic point groups are $m=\{E,M_x\}$ for $\mm\parallel x$, $m'=\{E,M_x\mathcal T\}$ for
$\mm\parallel y$, and $3m'$ (generated by $C_3$ and $M_x\mathcal T$) for $\mm\parallel z$.

\subsection*{S7.2. Allowed components}

We use $\sigma^{\mu;\nu\lambda}$ with $\nu\lambda$ symmetric and in-plane indices only. A
unitary operation $g$ requires $\sigma=g\sigma$. An antiunitary operation $g\mathcal T$ requires $\sigma=g\sigma$ for the
$\mathcal T$-even shift and ballistic tensors and $\sigma=-g\sigma$ for the $\mathcal T$-odd injection tensor, since $\mathcal T$
reverses the current but not the dc product $E^\nu E^{\lambda*}$ of a linearly polarized field. $M_x$ changes the sign of every
component with an odd number of $x$ indices. Table~\ref{S:tab:sym} lists the result.

\begin{table*}[tp]
\caption{Allowed in-plane components ($\sigma^{xxy}\equiv\sigma^{x;xy}$, etc.) and the unpolarized current.}
\label{S:tab:sym}
\begin{ruledtabular}
\begin{tabular}{llll}
case (group) & shift and ballistic ($\mathcal T$-even) & injection ($\mathcal T$-odd) & unpolarized $\mathbf J$ \\
\hline
pristine ($D_{3h}$, $\mathcal T$) & $\sigma^{yyy}=-\sigma^{yxx}=-\sigma^{xxy}$ & none & 0 \\
$\mm\parallel x$ ($m$) & $\sigma^{yyy},\sigma^{yxx},\sigma^{xxy}$ & $\sigma^{yyy},\sigma^{yxx},\sigma^{xxy}$ & $J_y$ (all
currents) \\
$\mm\parallel y$ ($m'$) & $\sigma^{yyy},\sigma^{yxx},\sigma^{xxy}$ & $\sigma^{xxx},\sigma^{xyy},\sigma^{yxy}$ & $J_y$ (even),
$J_x$ (injection) \\
$\mm\parallel z$ ($3m'$) & $\sigma^{yyy}=-\sigma^{yxx}=-\sigma^{xxy}$ & $\sigma^{xxx}=-\sigma^{xyy}=-\sigma^{yxy}$ & 0 \\
\end{tabular}
\end{ruledtabular}
\end{table*}

\subsection*{S7.3. Unpolarized current for in-plane $\mm$}

To first order in $\Delta$ the unpolarized current is linear in $\mm$,
$J_a=\chi_{ab}m_b$. $C_3$ allows only $\chi_{ab}=\alpha\delta_{ab}+\beta\epsilon_{ab}$, and $M_x$ (which keeps $m_x$ for
$\mm\parallel x$) forbids $J_x$, so $\alpha=0$ and $\mathbf J_{\rm unpol}=\beta\,\hat z\times\mm$. For the injection current this
agrees with Table~\ref{S:tab:sym}: $J_y$ for $\mm\parallel x$ and $J_x$ for $\mm\parallel y$.

\subsection*{S7.4. Why the exchange must be layer selective}

With the same exchange on both S layers (or on Mo only), the layer keeps
$\sigma_h\mathcal T$: $\sigma_h$ reverses an in-plane $\mm$ and $\mathcal T$ restores it. $\sigma_h$ leaves all in-plane
indices unchanged, so $\sigma_h\mathcal T$ forces the in-plane injection tensor to vanish for in-plane $\mm$. The exchange on
one S layer breaks $\sigma_h\mathcal T$ and makes the in-plane injection current possible.

\subsection*{S7.5. Polarization rule for $\mm\parallel z$}

For linear polarization at angle $\theta$ from $x$, the $3m'$ forms give
$\mathbf J_{\rm shift}\propto(-\sin2\theta,-\cos2\theta)$ and $\mathbf J_{\rm inj}\propto(\cos2\theta,-\sin2\theta)$, which are
perpendicular for every $\theta$; the ballistic current follows the shift pattern. Without $C_3$, only $M_x\mathcal T$ remains.
The $\mathcal T$-even currents then have $J_x=2\sigma^{x;xy}\cos\theta\sin\theta$ and the injection current
$J_y=2\sigma^{y;xy}\cos\theta\sin\theta$, so for polarization along ($\theta=90^\circ$) or across ($\theta=0$) the mirror plane
the injection current flows along $x$, perpendicular to the mirror plane, and the shift and ballistic currents along $y$. The
same holds for unpolarized light (Sec.~S11).

\subsection*{S7.6. Numerical checks}

Table~\ref{S:tab:symres} lists the largest symmetry-forbidden component relative to the largest
allowed one for the $n_k=72$ runs ($6v\times8c$, full spectrum, PBEsol bands, $\eta=50$\,meV, $\tau$-proportional currents).
The ballistic and injection residuals of a few $10^{-4}$ are what the $\tau$ extrapolation leaves of the
$\tau$-independent part, whose velocity matrix elements between split bands are not covariant (Sec.~S2.6); in the
$2v\times2c$ basis they are below $10^{-4}$, and the raw $\tau=30$\,fs currents of the $6v\times8c$ basis violate $C_3$ at
the 1\,\% level. With the complete velocity they drop to a few $10^{-8}$ (HSE-corrected bands) and $10^{-10}$ (pristine, PBEsol
bands; Sec.~S2.6).

\begin{table*}[tp]
\caption{Largest forbidden component relative to the largest allowed one, and $C_3$ residuals
($|\sigma^{yyy}+\sigma^{yxx}|/|\sigma^{yyy}|$ for the $\mathcal T$-even and $|\sigma^{xxx}+\sigma^{xyy}|/|\sigma^{xxx}|$ for the
injection tensor).}
\label{S:tab:symres}
\begin{ruledtabular}
\begin{tabular}{lccc}
case & shift & ballistic & injection \\
\hline
pristine & $5\times10^{-6}$ ($C_3$: $5\times10^{-6}$) & $3\times10^{-4}$ ($C_3$: $4\times10^{-4}$) & $|\sigma|\le2\times10^{-12}$ \\
$\mm\parallel x$ & $5\times10^{-6}$ & $3\times10^{-4}$ & $1.4\times10^{-4}$ \\
$\mm\parallel y$ & $5\times10^{-6}$ & $3\times10^{-4}$ & $1.4\times10^{-4}$ \\
$\mm\parallel z$ & $5\times10^{-6}$ ($C_3$: $5\times10^{-6}$) & $3\times10^{-4}$ ($C_3$: $4\times10^{-4}$) & $6\times10^{-10}$
($C_3$: $3\times10^{-9}$) \\
\end{tabular}
\end{ruledtabular}
\end{table*}

\section*{S8. Valley-resolved analysis}
\label{S:sec:valley}

This section splits the currents into the contributions of the K and K$'$ valleys, shows how out-of-plane exchange
converts the pure valley current into a charge current, and how in-plane exchange produces a current that is the same in
both valleys.

\subsection*{S8.1. Decomposition}

Because $\Vt$ is diagonal in $\kk$, the $\kk$ sum in Eq.~\eqref{S:eq:J} splits exactly into the
Voronoi cells of K and K$'$ (points on the cell boundary are shared equally). A general in-plane tensor contains two vector
($\ell=1$) parts and two hexapolar ($\ell=3$) parts. A single valley keeps $C_3$, which removes the vectors, but no mirror, so
both hexapolar parts survive,
\begin{equation}
\begin{aligned}
 \mathcal A&=\tfrac14\big(\sigma^{y;yy}-\sigma^{y;xx}-2\sigma^{x;xy}\big),\\
 \mathcal B&=\tfrac14\big(\sigma^{x;xx}-\sigma^{x;yy}-2\sigma^{y;xy}\big).
\end{aligned}
\end{equation}
In the pristine layer each valley carries only $\mathcal A$ and $\mathcal B$. $M_x$ exchanges the valleys, so
$\mathcal A_{K'}=\mathcal A_K$ and $\mathcal B_{K'}=-\mathcal B_K$. $\mathcal T$ also exchanges the valleys and, by
Eq.~\eqref{S:eq:TR}, maps the retarded onto minus the advanced solution, $X^\rret_{K'}=-X^\radv_K$. Together,
\begin{equation}
\begin{aligned}
 \mathcal A^\rret_K&=-\mathcal A^\radv_K\quad(\text{purely ballistic}),\\
 \mathcal B^\rret_K&=\mathcal B^\radv_K\quad(\text{injection-like}).
\end{aligned}
\end{equation}
In the IPA, $J_\rret=J_\radv$ forces $\mathcal A_K=0$, and linearly polarized light drives only a pure valley current
$\mathcal B_K=-\mathcal B_{K'}$~\cite{S:SZX15}.

\subsection*{S8.2. Numbers}

\begin{figure*}[tp]
\centering
\includegraphics[width=\textwidth]{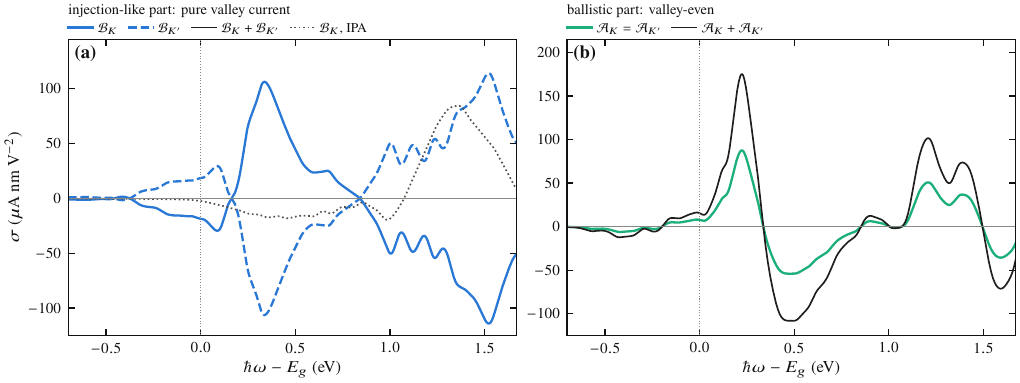}
\caption{Valley-resolved currents of pristine MoS$_2$ ($n_k=72$, $6v\times8c$ basis, full spectrum, PBEsol bands,
$\varepsilon_{\rm env}=1$, $\eta=50$\,meV, $\tau$-proportional currents at $\tau=30$\,fs). (a) Injection-like part $\mathcal
B$: a pure valley current, $\mathcal B_{K'}=-\mathcal B_K$; dotted: $\mathcal B_K$ in the IPA of the same basis. (b) Ballistic
part $\mathcal A_K=\mathcal A_{K'}$, which exists only with the electron--hole interaction.}
\label{S:fig:valley}
\end{figure*}

Figure~\ref{S:fig:valley} shows the per-valley currents of pristine MoS$_2$ ($n_k=72$, $6v\times8c$
basis, full spectrum, PBEsol bands, $\varepsilon_{\rm env}=1$). The K-valley currents are evaluated in the same Lanczos space
as the total currents, with the $\kk$ points of the Voronoi cell of K, and those of K$'$ follow as the difference. The relations
above hold to $10^{-12}$. In the band-nesting region $|\mathcal B_K|$ reaches 106\units{} at $E_g+0.34$\,eV (186\units{} for
$\eta=25$\,meV), and $\mathcal A_K=\mathcal A_{K'}$ reaches 88\units{} at $E_g+0.22$\,eV, half of the ballistic charge current.
In the IPA of the same basis the valley current is largest at the band-nesting resonance, $|\mathcal B_K|\approx85$\units{} at
$E_g+1.36$\,eV. Above $E_g+1$\,eV the excitonic and IPA valley currents have opposite signs, and the excitonic $|\mathcal
B_K|$ reaches 114\units{} at $E_g+1.52$\,eV. For $\mm\parallel z$ the magnetic injection current is a small imbalance of this valley current: in the same
calculations ($\Delta=30$\,meV, band-nesting region) its hexapolar part is 2.7\,\% of $|\mathcal B_K|$ (8.8\,\% for
$\eta=25$\,meV; 1.6\,\% in the $2v\times2c$ basis). For $\mm\parallel x$ the unpolarized injection current has a different
origin (Sec.~S8.3); its peak is 10\,\% of $|\mathcal B_K|$ (13.5\,\% for $\eta=25$\,meV; 6\,\% in the $2v\times2c$ basis), a
comparison of scales rather than a conversion efficiency.

\subsection*{S8.3. Valley-to-charge conversion}

\begin{figure}[t]
\centering
\includegraphics[width=\columnwidth]{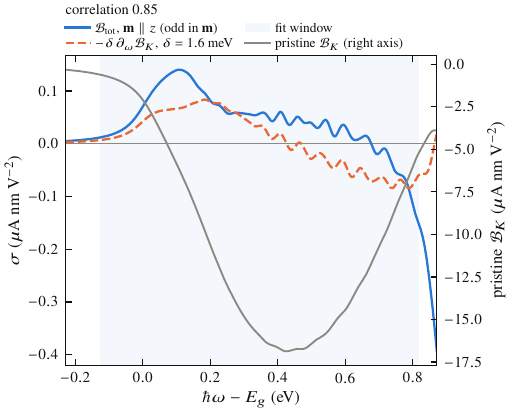}
\caption{Valley-to-charge conversion for $\mm\parallel z$ (IPA, $n_k=135$, PBEsol bands): the odd-in-$\mm$ hexapolar charge
current compared with $-\delta\,\partial\mathcal B_K/\partial(\hbar\omega)$ of the pristine valley current for one $\delta=1.6$\,meV, fitted for
$\hbar\omega-E_g=-0.13$ to 0.82\,eV ($\eta=50$\,meV, $\tau=30$\,fs).}
\label{S:fig:conv}
\end{figure}

For $\mm\parallel z$ each valley keeps $C_3$, but the valleys shift by $\pm\delta/2$, where $\delta$ is the full
K--K$'$ splitting.
With $x=\hbar\omega$, $\mathcal B_{\rm tot}(x)\simeq\mathcal B_K(x-\delta/2)+\mathcal B_{K'}(x+\delta/2)=-\delta\,\partial_x
\mathcal B_K(x)$. In the IPA ($n_k=135$) a single fitted $\delta=1.6$\,meV reproduces the hexapolar charge current with
correlation 0.85 (Fig.~\ref{S:fig:conv}). This is close to the K--K$'$ splitting of the bright A transitions, 1.8\,meV. The
bright A and B transitions split by $+1.8$ and $-1.8$\,meV and the spin-forbidden ones by $\pm10.6$\,meV (Sec.~S1.3), so a
rigid shift is an approximation;
exchange-induced changes of the dipoles and velocities make up the rest. In-plane $\mm$ does not make the valleys inequivalent: for $\mm\parallel x$ the remaining mirror $M_x$ maps K onto
K$'$ (Sec.~S8.1), so the $\ell=1$ current along $y$ is the same in both valleys. In-plane $\mm$ instead breaks $C_3$ inside
each valley, mainly by mixing the nearly degenerate conduction-band spin doublet, and produces the $\ell=1$ (unpolarized)
current. Each valley then also carries an
odd-in-$\mm$ $J_x$ of opposite sign in K and K$'$, a transverse pure valley current; with excitons it reaches 1.3\units, 3.3
times the IPA value ($\eta=50$\,meV).

\section*{S9. Band-nesting exciton and full-spectrum comparison}
\label{S:sec:c}

This section analyzes the band-nesting (C) exciton, lists the full-spectrum peak values, and compares the
full spectrum with truncated spectra.

\subsection*{S9.1. The C exciton}

The strongest BSE features at $\varepsilon_{\rm env}=1$ come from the band-nesting (C)
exciton~\cite{S:Carvalho13,S:Qiu13}. Its polarization weight lies away from the K points (mean $|\kk-{\rm K}|=0.61$\,\AA$^{-1}$),
where the conduction and valence bands run parallel and the joint density of states is large. With the HSE-corrected bands the
absorption maximum lies at $E_g+0.43$, 0.67, 0.79, 0.87, and 0.91\,eV for $\varepsilon_{\rm env}=1$, 2, 3, 4, and 4.5,
compared with $E_g+1.25$\,eV in the IPA. At $\varepsilon_{\rm env}=1$ the C resonance is thus red-shifted by $\approx0.8$\,eV, more than the
A-exciton binding energy (0.57\,eV), as expected for a nesting resonance with a large reduced mass. In the unpolarized
injection current the C exciton itself gives a lobe of the sign opposite to the IPA resonance (column ``at C'' of
Table~\ref{S:tab:full}), and transitions into the third to sixth conduction bands give features of the IPA sign 0.1--0.4\,eV
above it. For $\eta=50$\,meV these features dominate and the negative lobe is washed out; for $\eta=25$\,meV both are
resolved and comparable.

\subsection*{S9.2. Peak values}

Table~\ref{S:tab:full} lists the full-spectrum peaks in the band-nesting region. The shift current
is 1.54--1.78 times the IPA peak for $\eta=50$\,meV and 1.68--1.97 times for $\eta=25$\,meV, inside the bound of 2 of
Ref.~\cite{S:BI26}. The injection current is 0.69--1.18 of the IPA for $\eta=50$\,meV and 0.97--1.58 for $\eta=25$\,meV. With
increasing screening its peak moves from the C exciton region ($E_g+0.6$\,eV) to the features 0.3\,eV above the C exciton
($E_g+1.2$\,eV), which approach the IPA resonance, and grows from 12.0 to 20.3\units. For
unpolarized light the residual even parts stay small: the injection current exceeds the residual shift current by factors
44--62 and the residual ballistic current by factors 7--32. At the injection peak itself ($\eta=50$\,meV) the unpolarized
ballistic and shift currents partly cancel for the suspended layer ($+0.47$ and $-0.12$\units{} at $E_g+0.58$\,eV) and add
for hBN encapsulation ($+0.52$ and $+0.28$\units{} at $E_g+1.23$\,eV); their sums are 2.9 and 3.9\,\% of the injection
current (2.3 and 4.6\,\% with
the slope from 100 and 300\,fs, Sec.~S2.6). An error of 17\,\% in the shift current, the largest deviation of the IPA
benchmark in Sec.~S2.7, would change these percentages by less than 0.3 percentage points, assuming the same relative error in the residual
shift current; this is a sensitivity estimate, not an error bound.

\begin{table*}[tp]
\caption{Full-spectrum peaks ($6v\times8c$, HSE-corrected bands, standard kernel, $\mm\parallel x$, $\Delta=30$\,meV, $\tau=30$\,fs,
$\tau$-proportional injection and ballistic currents; $\eta$ in meV, currents in \units, positions in eV relative to $E_g$; peaks
in the band-nesting region from 0.3\,eV below to 0.5\,eV above the absorption maximum). ``inj.\ unpol.'' is
$\sigma_{\rm unpol}=\sigma^{y;xx}+\sigma^{y;yy}$ of the injection current; ``at C'' is its value at the absorption maximum.
Ratios are BSE/IPA peaks of the unpolarized injection and the shift current, with the IPA in the same basis. The last column
gives the largest residual even parts (ballistic, shift) for unpolarized light. The ballistic peaks for $\eta=25$\,meV are
converged in $n_k$ only to 10--30\,\% (Table~\ref{S:tab:conv}).}
\label{S:tab:full}
\begin{ruledtabular}
\begin{tabular}{cccccccccc}
$\eta$ & $\varepsilon_{\rm env}$ & inj.\ unpol. & at C & inj.\ $\sigma^{y;yy}$ & ballistic $\sigma^{y;yy}$ & shift $\sigma^{y;yy}$ &
inj./IPA & shift/IPA & residual \\
\hline
50 & 1 & $+12.0$ ($+0.58$) & $+6.4$ & $+10.4$ & 203 ($+0.47$) & $+39.0$ ($+0.40$) & 0.70 & 1.78 & 0.56, 0.24 \\
50 & 2 & $+11.8$ ($+0.80$) & $+6.0$ & $+10.0$ & 167 ($+0.69$) & $+37.4$ ($+0.64$) & 0.69 & 1.70 & 0.67, 0.27 \\
50 & 3 & $+13.6$ ($+1.15$) & $+4.5$ & $+10.0$ & 141 ($+0.82$) & $+35.7$ ($+0.76$) & 0.79 & 1.63 & 0.67, 0.29 \\
50 & 4 & $+18.4$ ($+1.20$) & $+4.1$ & $+13.1$ & 122 ($+0.90$) & $+34.5$ ($+0.85$) & 1.07 & 1.57 & 0.65, 0.30 \\
50 & 4.5 & $+20.3$ ($+1.23$) & $+3.5$ & $+14.1$ & 111 ($+0.92$) & $+33.9$ ($+0.88$) & 1.18 & 1.54 & 0.64, 0.33 \\
25 & 1 & $-26.6$ ($+0.41$) & $-26.6$ & $-33.8$ & 329 ($+0.47$) & $+65.2$ ($+0.40$) & 1.10 & 1.97 & 2.36, 0.52 \\
25 & 2 & $+26.3$ ($+0.80$) & $-24.0$ & $-32.8$ & 265 ($+0.69$) & $+62.1$ ($+0.63$) & 1.09 & 1.87 & 2.82, 0.54 \\
25 & 3 & $+23.3$ ($+1.17$) & $-18.2$ & $-29.4$ & 216 ($+0.82$) & $+58.3$ ($+0.76$) & 0.97 & 1.76 & 3.57, 0.51 \\
25 & 4 & $+34.8$ ($+1.22$) & $-25.2$ & $-30.0$ & 190 ($+0.90$) & $+55.7$ ($+0.84$) & 1.45 & 1.68 & 4.17, 0.61 \\
25 & 4.5 & $+38.0$ ($+1.24$) & $-20.7$ & $+27.2$ & 193 ($+0.92$) & $+55.6$ ($+0.87$) & 1.58 & 1.68 & 4.08, 0.69 \\
\end{tabular}
\end{ruledtabular}
\end{table*}

\subsection*{S9.3. Ballistic versus shift current}

Budkin and Ivchenko~\cite{S:BI26} find, for a two-band model with parabolic bands
at the K points and the 2D Coulomb interaction, $\sigma_{\rm ball}/\sigma_{\rm shift}=-2l/a_B$ in the continuum above the
gap ($l$: mean free path, $a_B$: exciton Bohr radius), i.e., antiparallel currents whose ratio grows with $\tau$ and with
photon energy. Table~\ref{S:tab:edge} shows that our currents behave in this way in the continuum between the band edge and the
C exciton, with ratios of $-2$ to $-11$; at $\tau=10$, 30, and 100\,fs the ballistic current at $E_g+0.4$\,eV for
$\varepsilon_{\rm env}=4.5$ is 2.4, 7.5, and 25.0\units{} while the shift current stays at $-2.4$\units. At the C exciton,
far from the K points (Sec.~S9), the two currents are parallel. One difference remains: below the C exciton the
excitonic shift current has the sign opposite to the small IPA shift current of the same basis, in the $2v\times2c$,
$4v\times6c$, and $6v\times8c$ bases alike, whereas in the two-band model the Coulomb interaction multiplies the shift current
by the positive Sommerfeld factor. Likely causes are the admixture of states far from K into the compact excitons of the
Rytova--Keldysh interaction, where the IPA shift current changes sign ($\hbar\omega-E_g\approx0.55$\,eV), and the spin--orbit
split A and B bands absent from the two-band model.

\begin{table*}[tp]
\caption{Ballistic and shift currents $\sigma^{y;yy}$ below the C exciton ($6v\times8c$, HSE-corrected bands,
$\Delta=30$\,meV, $\mm\parallel x$, $\eta=50$\,meV, $\tau=30$\,fs; \units). The absorption maximum lies at $E_g+0.43$ and
$E_g+0.91$\,eV.}
\label{S:tab:edge}
\begin{ruledtabular}
\begin{tabular}{ccccccc}
$\varepsilon_{\rm env}$ & $\hbar\omega-E_g$ (eV) & ballistic & shift & ratio & IPA shift & \\
\hline
1 & 0.05 & $+13.7$ & $-3.1$ & $-4.4$ & $+1.0$ & \\
1 & 0.10 & $+20.0$ & $-3.2$ & $-6.2$ & $+1.2$ & \\
1 & 0.15 & $+19.8$ & $-3.1$ & $-6.4$ & $+1.4$ & \\
1 & 0.20 & $+24.6$ & $-2.2$ & $-11.3$ & $+1.6$ & \\
4.5 & 0.30 & $+3.0$ & $-1.8$ & $-1.7$ & $+1.3$ & \\
4.5 & 0.40 & $+7.5$ & $-2.4$ & $-3.1$ & $+0.8$ & \\
4.5 & 0.50 & $+10.2$ & $-3.1$ & $-3.3$ & $+0.3$ & \\
4.5 & 0.60 & $+12.2$ & $-3.4$ & $-3.6$ & $-0.1$ & \\
4.5 & 0.70 & $+14.9$ & $-2.0$ & $-7.6$ & $-0.6$ & \\
\end{tabular}
\end{ruledtabular}
\end{table*}

\subsection*{S9.4. Continuum benchmark}

Because Ref.~\cite{S:BI26} assumes parabolic bands and the unscreened Coulomb interaction, the comparison of Sec.~S9.3 is
qualitative. Here we evaluate our expression for the ballistic current in their model and compare it with their analytic
result.

\emph{Model and controlled limit.} One valley of a two-band model with reduced mass $\mu$ and the interaction
$e^2/\varepsilon r$ has the Bohr radius $a_B=\hbar^2\varepsilon/\mu e^2$, the $1s$ binding energy
$E_B=2\mu e^4/\varepsilon^2\hbar^2$, and $\hbar^2k_\omega^2/2\mu=\hbar\omega-E_g$; $l=\hbar k_\omega\tau/\mu$. With one
valence and one conduction band, $w=1$. We evaluate $\sigma^{y;yy}$ of one valley ($y$ along the twofold axis, the $x$
axis of Ref.~\cite{S:BI26}), $\sigma/\tau\propto-(\eta/\pi)\,{\rm Re}\langle P|\hbar\tilde V_y|P\rangle$ with
$P=(H-\hbar\omega-i\eta)^{-1}b$ [Eq.~\eqref{S:eq:J}]. Time reversal maps one valley onto the other and does not by itself
remove the injection-like current of a single valley (Sec.~S8). This component, however, belongs to the valley-even part
$\mathcal A$ of Sec.~S8, which the mirror and time reversal together make purely ballistic; the injection-like valley
current appears only in $\mathcal B$ (e.g., $\sigma^{x;xx}$). Accordingly, the one-valley $\sigma^{y;yy}$ vanishes in the
IPA ($c\to0$ below). Both valleys give the same ballistic and shift currents, so $c$ is also the ratio for the
valley-summed charge current. Reference~\cite{S:BI26} lets the coherence between pair states $\nu$ and $\nu'$ decay at
$\gamma_\nu+\gamma_{\nu'}$, the sum of their dephasing rates. The second-order density matrix is then pure,
$\rho_{\nu\nu'}=p_\nu p^*_{\nu'}$, with $p$ the polarization computed with dephasing $\hbar\gamma$, and their current
${\rm Tr}\,\rho\tilde V$ equals ours for $\eta=\hbar\gamma=\hbar/2\tau$. Their long-$\tau$ result is therefore the
$\eta\to0$ limit of our $\sigma_{\rm ball}/\tau$. This benchmark tests the formalism in this controlled limit. For MoS$_2$
we choose $\eta$ (50 or 25\,meV) and $\tau$ (slope from 30 and 100\,fs) independently, and that choice is not tested here.

\emph{Method.} The source of one valley, $b(\mathbf q)=b_0+b_+qe^{i\varphi_q}+b_-qe^{-i\varphi_q}$ with $\mathbf q$
measured from the valley, is a point source: $b_0\delta(\mathbf r)$ plus $-ib_\pm(\partial_x\pm i\partial_y)\delta(\mathbf r)$
from the warping terms. Its shift vector is $R_y=-{\rm Re}(b_+-b_-)/b_0$ for real $b_0$. We write $P=Gb$ with the radial
Green's functions $g_m(r,r')=-(2\mu/\hbar^2)R^{\rm reg}_m(r_<)R^{\rm out}_m(r_>)/W_m$ of the Coulomb problem at the complex
energy $\hbar\omega-E_g+i\eta$, where $R^{\rm reg}_m$ is regular at $r=0$, $R^{\rm out}_m$ decays at large $r$ (the
outgoing wave), and $W_m=r(R^{\rm reg}_mR^{\rm out\prime}_m-R^{\rm reg\prime}_mR^{\rm out}_m)$. Only $m=0$ and $\pm1$
enter. Both solutions are integrated numerically between $10^{-4}$\,\AA{} and $30/{\rm Im}\,k$, the regular one from its
series ($R^{\rm reg}_0=1-2r/a_B+\dots$, $R^{\rm reg}_1=r+\dots$) and the outgoing one from its asymptotic Coulomb form. The
source $i\partial_yb$ of the shift current is a point source, so the shift current is $Z$ times its IPA value with
$Z={\rm Im}\,G(0,0)/{\rm Im}\,G_0(0,0)$, as in Ref.~\cite{S:BI26}. The source amplitudes then cancel in
\begin{gather*}
 c\equiv-\frac{\sigma_{\rm ball}}{\sigma_{\rm shift}}\,\frac{a_B}{l}=\frac{2\pi a_B\,{\rm Re}\,X}{k_\omega\langle\psi_0|\psi_0\rangle},\\
 X=K_0^*K_1\int_0^\infty R^{\rm out*}_0\,\big(rR^{\rm out}_1\big)'\,dr,
\end{gather*}
where $\psi_0=K_0R^{\rm out}_0$ and $K_1R^{\rm out}_1e^{i\varphi}$ are the responses to $b_0=1$ and $b_+=1$,
$K_0=A_0R^{\rm reg}_0(0)/2\pi$, $K_1=iA_1R^{\rm reg\prime}_1(0)/\pi$, and $A_m=-2\mu/\hbar^2W_m$. Without interaction,
$Z\to1$ and $c\to0$ as $\eta\to0$.

\emph{Results.} Table~\ref{S:tab:bi26} gives $Z$ and $c$ for $\varepsilon=10$ and $\hbar^2/2\mu=29.3$\,eV\,\AA$^2$
($a_B=40.7$\,\AA, $E_B=70.8$\,meV). $Z$ agrees with the Sommerfeld factor $\mathcal Z_{2D}=2/[1+\exp(-2\pi/k_\omega a_B)]$
of Ref.~\cite{S:BI26} to 0.1\,\%, and the extrapolated $c$ (2.01--2.03 for $k_\omega a_B=1.7$--4.1) recovers the analytic coefficient
of $\sigma_{\rm ball}/\sigma_{\rm shift}=-2l/a_B$ [their Eqs.~(42) and (51)] to within about 2\,\% in this whole range. For $\eta\le20$\,meV, $c$
stays within 8\,\% of 2.

\emph{The coefficient in Ref.~\cite{S:BI26}.} Their Eq.~(40) contains $f_{0,1}(k,k)$ of their Eq.~(A6),
$f_{0,1}=-\cos(-\pi/2-\delta_0+\delta_1)/\pi=\sin(\delta_0-\delta_1)/\pi$, with the 2D Coulomb phases
$\delta_m=\arg\Gamma(\tfrac12+|m|-i/ka_B)$ of their Eq.~(A5). Since $\Gamma(\tfrac32-iy)=(\tfrac12-iy)\,\Gamma(\tfrac12-iy)$,
$\delta_0-\delta_1=\arctan(2/ka_B)$ and $f_{0,1}=2/(\pi\sqrt{k^2a_B^2+4})$, twice their Eq.~(A7). Then
$\pi f_{0,1}\sqrt{1/4+1/(ka_B)^2}=1/ka_B$, and their Eq.~(40), summed over the two valleys, reproduces their Eq.~(41)
for every $ka_B$; with Eq.~(A7) as printed it would give half of it, $\sigma_{\rm ball}/\sigma_{\rm shift}=-l/a_B$. Our
result, within about 2\,\% of $c=2$, supports their Eqs.~(41) and (42).

\emph{Implementation.} The lattice checks of Sec.~S2.7 (a two-orbital honeycomb model with this $\kk\cdot\mathbf p$ limit)
test the code; the values of $c$ above refer to the continuum model.

\begin{table}[t]
\caption{Continuum benchmark against Ref.~\cite{S:BI26} (one valley, parabolic bands, unscreened Coulomb interaction,
$\varepsilon=10$, $\hbar^2/2\mu=29.3$\,eV\,\AA$^2$). $Z$: Sommerfeld factor of the shift current at the smallest $\eta$;
$\mathcal Z_{2D}$ and $c=2$: Ref.~\cite{S:BI26}. $c_\eta=-(\sigma_{\rm ball}/\sigma_{\rm shift})(a_B/l)$ for $\eta=20$, 10, 5,
and 2.5\,meV, and $c_0$ its linear extrapolation to $\eta\to0$ from the two smallest $\eta$ (for $\hbar\omega-E_g=0.05$\,eV from 1.25 and
0.625\,meV, where $c=2.065$ and 2.042).}
\label{S:tab:bi26}
\begin{ruledtabular}
\begin{tabular}{ccccccccc}
$\hbar\omega-E_g$ (eV) & $k_\omega a_B$ & $Z$ & $\mathcal Z_{2D}$ & $c_{20}$ & $c_{10}$ & $c_5$ & $c_{2.5}$ & $c_0$ \\
\hline
0.05 & 1.68 & 1.954 & 1.954 & 2.01 & 2.12 & 2.12 & 2.09 & 2.02 \\
0.10 & 2.38 & 1.868 & 1.867 & 1.89 & 1.99 & 2.02 & 2.02 & 2.03 \\
0.15 & 2.91 & 1.793 & 1.793 & 1.86 & 1.96 & 1.99 & 2.00 & 2.01 \\
0.20 & 3.36 & 1.732 & 1.733 & 1.85 & 1.94 & 1.98 & 2.00 & 2.01 \\
0.30 & 4.12 & 1.642 & 1.643 & 1.85 & 1.93 & 1.97 & 1.99 & 2.01 \\
\end{tabular}
\end{ruledtabular}
\end{table}

\subsection*{S9.5. Truncated windows}

With only the lowest 3000 states of the $2v\times2c$ basis ($\hbar\omega<E_g+0.57$\,eV at $\varepsilon_{\rm env}=1$) the BSE
window contains the excitonic C peak, while the corresponding IPA window contains only the weak A/B continuum, because the IPA
C resonance lies higher. Peak ratios within such a window are 7--17 and wrongly suggest a large excitonic enhancement. The
comparison must use the full spectrum.

\section*{S10. Exchange at a \texorpdfstring{M\lowercase{o}S$_2$/C\lowercase{r}B\lowercase{r}$_3$}{MoS2/CrBr3} interface}
\label{S:sec:crbr3}

This section derives the exchange of a real MoS$_2$/CrBr$_3$ interface from first principles, transfers it
to the Wannier model, and repeats the current calculation with it.

\subsection*{S10.1. Structure and calculations}

We place a $2\times2$ supercell of MoS$_2$ on a $1\times1$ cell of monolayer
CrBr$_3$ with $a=6.281$\,\AA, twice the lattice constant of the Wannier model (3.1404\,\AA). MoS$_2$ is therefore unstrained and its K and
K$'$ points are those of the model; CrBr$_3$ is strained by less than 1\,\%. CrBr$_3$ lies below MoS$_2$, so the bottom S
layer faces the magnet. The three $C_3$-symmetric registries are labeled by the MoS$_2$ column above the center of the Cr
hexagon: Mo (hMo), S (hS), or the hollow site (hH). Rotating CrBr$_3$ by $60^\circ$ gives their mirror images. We use
Quantum ESPRESSO~\cite{S:QE17} with PBEsol~\cite{S:PBEsol}, scalar-relativistic norm-conserving PseudoDojo
potentials~\cite{S:Hamann13,S:vanSetten18}, DFT-D3 dispersion with Becke--Johnson damping and the three-body
term~\cite{S:Grimme10,S:Grimme11}, and $U=3$\,eV on Cr-$3d$ (Dudarev form~\cite{S:Dudarev98}, orthogonalized atomic
projectors~\cite{S:Timrov20}). The spins are collinear; we use a $12\times12$ $\kk$ mesh, 0.01\,Ry Marzari--Vanderbilt smearing,
and a period of 30\,\AA. All atoms are relaxed at fixed cell to residual forces below $10^{-4}$\,Ry/bohr (cutoffs 90 and
720\,Ry). The final self-consistent calculations and the projections onto atomic orbitals use 90 and 360\,Ry and the 2D
Coulomb cutoff~\cite{S:Sohier17}. Repeating them with 720\,Ry and without the cutoff changes the splittings below by at most
0.01\,meV and the fitted exchange parameters by at most 0.1\,meV. Spin--orbit coupling is left out of this step. The
exchange is a spin-dependent potential that enters at first order, and it is added afterwards to the Wannier model, which
keeps spin--orbit coupling; the fit below uses the orbital weights of the matched Wannier states, which include it. Because spin--orbit
coupling is absent in this step, the computed exchange does not depend on the spin direction, and the same parameters apply
for any direction of $\mm$.

\subsection*{S10.2. Energetics, moments, and spin splittings}

Table~\ref{S:tab:crbr3} summarizes the three registries. hMo is the most
stable, 10.7\,meV per cell below hH. The moments induced in MoS$_2$ are antiparallel to the Cr moments and twenty times
larger on the bottom than on the top S layer. We pair each MoS$_2$ state (MoS$_2$ weight $\ge80$\,\%) with its spin partner
and record the spin splitting $\delta_s=E_\uparrow-E_\downarrow$, where $\uparrow$ is parallel to the Cr moments. $\delta_s>0$
corresponds to
$\Delta>0$ in main-text Eq.~(1). For hMo the splittings range from $-15$ to $+42$\,meV between 1.8\,eV below and 2.4\,eV above
$E_F$ [Fig.~\ref{S:fig:crbr3}(a)]. They depend strongly on the band: the $\Gamma$ valence top splits by 22\,meV, but the K
valence and conduction edges split by only 1.2 and 2.0\,meV. A single $\Delta$ on the bottom-S $p$ orbitals, with or without
Mo-$d$ and top-S terms, fits these splittings with $R^2\approx0$. Fits within energy windows, with the L\"owdin weights of the
DFT states, give $\Delta_{p_z}=33$--57\,meV for valence and 140--210\,meV for conduction states, small $p_{x,y}$ terms, and a
negligible Mo-$d$ term.

\begin{table*}[tp]
\caption{MoS$_2$/CrBr$_3$ registries. $E$ is the energy per cell relative to hMo, $d$ is the vertical S--Br distance, and $m$
are the moments within atomic spheres ($\mu_B$). $\delta$ is $E_\uparrow-E_\downarrow$ (meV) at the $\Gamma$ valence top
and at the K valence and conduction edges.}
\label{S:tab:crbr3}
\begin{ruledtabular}
\begin{tabular}{lccccccccc}
registry & $E$ (meV) & $d$ (\AA) & $m_{\rm Cr}$ & $m_{\rm Br,top}$ & $m_{\rm S,bot}$ & $m_{\rm S,top}$ & $m_{\rm Mo}$ &
$\delta_\Gamma^v$ & $\delta_K^v$, $\delta_K^c$ \\
\hline
hMo & 0 & 3.12 & 3.02 & $-0.098$ & $-3.5\times10^{-3}$ & $-1.7\times10^{-4}$ & $-1.4\times10^{-3}$ & 22.3 & 1.16, 1.98 \\
hH & 10.7 & 3.13 & 3.02 & $-0.098$ & $-3.0\times10^{-3}$ & $-1.5\times10^{-4}$ & $-1.1\times10^{-3}$ & 21.5 & $-0.43$, 1.48 \\
hS & 100.9 & 3.30 & 3.01 & $-0.095$ & $-0.6\times10^{-3}$ & $-0.3\times10^{-4}$ & $-0.3\times10^{-3}$ & 18.7 & 0.12, 0.63 \\
\end{tabular}
\end{ruledtabular}
\end{table*}

\subsection*{S10.3. Band-resolved exchange in the Wannier model}

The L\"owdin weights differ from the weights of the Wannier
functions; for the $\Gamma$ valence top the bottom-S $p_z$ weight is 0.25 versus 0.16. We therefore calibrate the exchange in
the Wannier basis. Each paired DFT state is matched to a state of $H_{\rm TB}$ at one of the four primitive $\kk$ points that
fold onto its supercell $\kk$ point. The energies are aligned at the K valence and conduction edges, and the match minimizes
$|\Delta E|/50\,{\rm meV}+L_1/0.1$, where $L_1$ is the distance between the layer-summed orbital weights. For hMo, 216 of 217
pairs are matched. We then fit
\begin{equation}
 \delta_s=2\big(\Delta_{p_z}f_{p_z}+\Delta_{p_{x,y}}f_{p_{x,y}}\big)
\end{equation}
with the bottom-S weights $f_{p_z}$ and $f_{p_{x,y}}$ of the matched Wannier states, separately in a valence window ($-0.55$ to $+0.25$\,eV around the K
valence top) and a conduction window ($-0.16$ to $+1.04$\,eV around the K conduction bottom). The K edges have no $p_z$ weight
by symmetry. $\Delta_{p_{x,y}}$ is fixed by their splittings and $\Delta_{p_z}$ by the rest of the window. The exchange then enters
as
\begin{equation}
\begin{split}
 H_{\rm ex}(\kk)&=\Pi_v(\kk)h_v\Pi_v(\kk)+\Pi_c(\kk)h_c\Pi_c(\kk),\\
 h_{v,c}&=\Big[\Delta^{v,c}_{p_z}|p_z\rangle\langle p_z|\\
 &\quad+\Delta^{v,c}_{p_{x,y}}\big(|p_x\rangle\langle p_x|+|p_y\rangle\langle p_y|\big)\Big]
 \otimes\hat\mm\cdot\bm\sigma ,
\end{split}
 \label{S:eq:hex}
\end{equation}
on the bottom S layer. Here $\Pi_v$ ($\Pi_c$) projects onto all valence (conduction) bands of $H_{\rm TB}$, as in the HSE06
correction of Sec.~S1.5. Equation~\eqref{S:eq:hex} is represented exactly on the $72\times72$ mesh; between mesh points
it is reproduced to $10^{-8}$\,eV, and its real-space matrix elements fall below $10^{-8}$\,eV beyond 40\,\AA. The $p_z$
orbital and the $(p_x,p_y)$ pair are invariant subspaces of the site symmetry, so Eq.~\eqref{S:eq:hex} has the same magnetic
group as main-text Eq.~(1). It omits the valence--conduction mixing by the exchange. With $\Delta^{v,c}_{p_z}=\Delta^{v,c}_{p_{x,y}}=30$\,meV
it reproduces the IPA injection peak of main-text Eq.~(1) to 1.5\,\%. Table~\ref{S:tab:crbr3fit} lists the parameters and compares the
band-edge splittings of the model with DFT. For hMo the model reproduces them within 0.13\,meV at K (0.02\,meV with full diagonalization) and within 3\,\% at
$\Gamma$.
For hH and hS it overestimates the $\Gamma$ splitting by 13 and 44\,\%. With this exchange and $\mm\parallel z$, the bright A
transitions of hMo split by $-0.6$\,meV, compared with $+1.8$\,meV for main-text Eq.~(1) with $\Delta=30$\,meV.

\begin{table*}[tp]
\caption{Band-resolved exchange (meV) in the Wannier basis, with the fit quality $R^2$ and the number of states $n$ per window.
The last column compares the first-order $\delta_s$ of the model at the $\Gamma$ valence top and the K valence and conduction
edges with DFT (Table~\ref{S:tab:crbr3}). ``hMo, free'' is the unconstrained two-parameter fit for hMo.}
\label{S:tab:crbr3fit}
\begin{ruledtabular}
\begin{tabular}{lccccccc}
 & \multicolumn{3}{c}{valence} & \multicolumn{3}{c}{conduction} & model $\delta$ \\
registry & $\Delta_{p_z}$ & $\Delta_{p_{x,y}}$ & $R^2$ ($n$) & $\Delta_{p_z}$ & $\Delta_{p_{x,y}}$ & $R^2$ ($n$) &
$\Gamma^v$; $K^v$, $K^c$ \\
\hline
hMo & 67.4 & 5.6 & 0.69 (34) & 305.7 & 13.4 & 0.68 (78) & 21.7; 1.17, 1.85 \\
hH & 75.5 & $-2.1$ & 0.80 (34) & 294.3 & 10.0 & 0.50 (73) & 24.4; $-0.44$, 1.35 \\
hS & 83.4 & 0.6 & 0.69 (33) & 266.9 & 4.3 & 0.34 (69) & 26.9; 0.12, 0.53 \\
hMo, free & 75.6 & $-17.6$ & 0.82 (34) & 271.1 & 26.8 & 0.74 (78) & 24.4; $-3.66$, 3.83 \\
\end{tabular}
\end{ruledtabular}
\end{table*}

\subsection*{S10.4. Sensitivity}

Table~\ref{S:tab:crbr3sens} repeats the self-consistent calculation for hMo with $U=2$ and 4\,eV, and with
MoS$_2$ moved rigidly 0.2 and 0.4\,\AA{} away from CrBr$_3$, which costs 29 and 92\,meV per cell. The last column gives the
main IPA injection peak (PBEsol bands, all bands, $n_k=72$, $\eta=50$\,meV) relative to the reference. $U$ moves weight
between $\Delta_{p_z}$, which decreases with $U$, and $\Delta_{p_{x,y}}$, which increases, and leaves the current unchanged.
The distance reduces all terms. The K-edge splittings fall in proportion to the induced moment on the bottom S layer, and
the $p_z$ terms somewhat more slowly.

\begin{table*}[tp]
\caption{Sensitivity of the exchange for hMo (meV; reference $U=3$\,eV at the relaxed distance). $m_{\rm S,bot}$ in
$10^{-3}\mu_B$; $\delta$ at the $\Gamma$ valence top and the K edges (DFT); $\Delta$ in the Wannier basis; last column: main IPA
injection peak relative to the reference.}
\label{S:tab:crbr3sens}
\begin{ruledtabular}
\begin{tabular}{lcccccc}
run & $m_{\rm S,bot}$ & $\delta_\Gamma^v$; $\delta_K^v$, $\delta_K^c$ & $\Delta^v_{p_z}$, $\Delta^v_{p_{x,y}}$ &
$\Delta^c_{p_z}$, $\Delta^c_{p_{x,y}}$ & peak \\
\hline
$U=2$\,eV & $-2.8$ & 23.7; 0.86, 1.59 & 85.2, 4.2 & 359.2, 10.8 & 0.99 \\
$U=3$\,eV (ref.) & $-3.5$ & 22.3; 1.16, 1.98 & 67.4, 5.6 & 305.7, 13.4 & 1 \\
$U=4$\,eV & $-4.3$ & 22.0; 1.49, 2.42 & 57.7, 7.2 & 246.9, 16.4 & 1.02 \\
$+0.2$\,\AA & $-2.1$ & 15.3; 0.68, 1.20 & 48.5, 3.3 & 237.2, 8.1 & 0.71 \\
$+0.4$\,\AA & $-1.2$ & 10.4; 0.39, 0.72 & 33.3, 1.9 & 183.9, 4.8 & 0.50 \\
\end{tabular}
\end{ruledtabular}
\end{table*}

\subsection*{S10.5. Currents}

\begin{figure*}[tp]
\centering
\includegraphics[width=\textwidth]{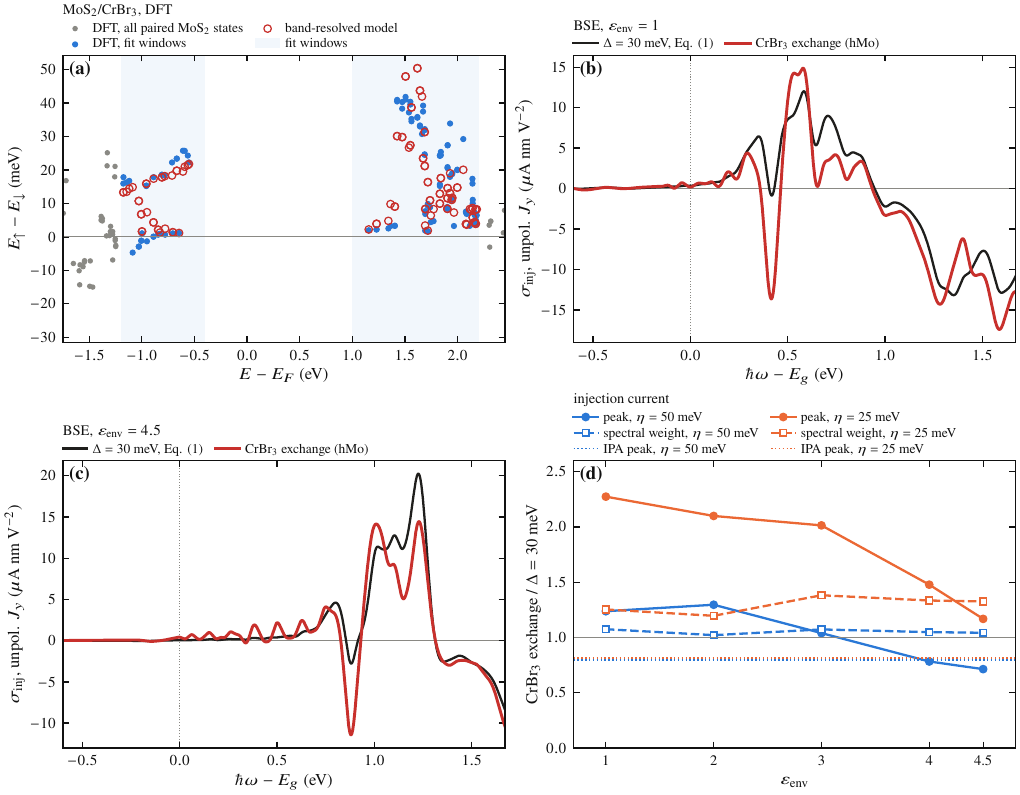}
\caption{MoS$_2$/CrBr$_3$ (hMo). (a) DFT spin splittings $E_\uparrow-E_\downarrow$ of the paired MoS$_2$ states (dots; blue
inside the two fit windows, shaded) and the band-resolved model, Eq.~\eqref{S:eq:hex}, for the matched Wannier states (open
circles). (b), (c) Unpolarized injection current ($\mm\parallel x$, full BSE in the $6v\times8c$ basis, $\eta=50$\,meV, $\tau=30$\,fs) with the
band-resolved exchange and with $\Delta=30$\,meV, for $\varepsilon_{\rm env}=1$ and 4.5. (d) Ratio of the peak magnitudes
(filled) and of the spectral weights (open) versus $\varepsilon_{\rm env}$; dotted lines: ratio of the IPA peaks
(same basis and bands). The oscillations within $\sim$0.4\,eV of the gap in (b) and (c) are a $\kk$-mesh effect
(Fig.~\ref{S:fig:nkripple}).}
\label{S:fig:crbr3}
\end{figure*}

We add Eq.~\eqref{S:eq:hex} with the hMo parameters and $\mm\parallel x$ to the HSE-corrected model and repeat
the full-spectrum BSE calculation ($6v\times8c$, $n_k=72$) for $\varepsilon_{\rm env}=1$--4.5. Figure~\ref{S:fig:crbr3} and
Table~\ref{S:tab:crbr3bse} compare the results with $\Delta=30$\,meV. The ballistic and shift currents under linearly polarized
light, which are even in $\mm$, change by at most 3\,\%. The symmetry-forbidden components stay below $4\times10^{-4}$ of the
allowed ones, as for main-text Eq.~(1) ($3\times10^{-4}$). The BSE keeps the line shape of the C resonance. The C exciton lobe
is larger with the band-resolved exchange, whereas the features above it are similar or smaller: the peak changes by a factor
0.71--1.30 for $\eta=50$\,meV, where the features above the C exciton dominate, and by 1.17--2.27 for 25\,meV, where the C
exciton lobe dominates (with the scaled kernel the factor is 0.73--0.75; Table~\ref{S:tab:scaled}). The spectral weight
changes by at most 7\,\% for $\eta=50$\,meV and increases by a factor 1.2--1.4 for $\eta=25$\,meV. For unpolarized light
the residual even parts are 0.9--1.2 (ballistic) and 0.32--0.37\units{} (shift) for $\eta=50$\,meV. The injection current
exceeds them by factors 13--16 and 40--45. In the IPA ($6v\times8c$) the main peak is 0.79 times the $\Delta=30$\,meV value
for hMo, 0.68 for hH, 0.47 for hS, and 1.14 for the unconstrained hMo fit (0.78, 0.68, 0.48, and 1.13 in the $2v\times2c$
basis).

\begin{figure*}[tp]
\centering
\includegraphics[width=\textwidth]{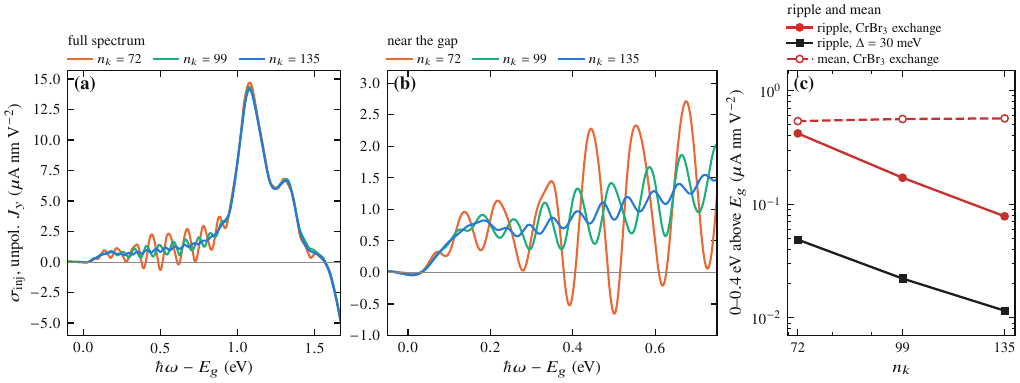}
\caption{$\kk$-mesh convergence of the near-gap injection current with the MoS$_2$/CrBr$_3$ exchange (hMo; IPA, $2v\times2c$, PBEsol bands,
$\mm\parallel x$, unpolarized $J_y$, $\eta=50$\,meV, $\tau=30$\,fs). (a) Full spectrum for $n_k=72$, 99, and 135. (b) The first
0.75\,eV above $E_g$. (c) Amplitude of the oscillation (rms deviation from the curve smoothed with a 50\,meV Gaussian, for
$\hbar\omega-E_g=0$--0.4\,eV) for the CrBr$_3$ exchange and for $\Delta=30$\,meV, and the mean current in the same window.}
\label{S:fig:nkripple}
\end{figure*}

The conduction-band $p_z$ term controls the current. In the IPA ($6v\times8c$), removing $\Delta^c_{p_z}$ lowers the main peak by
44\,\% and the current within 0.4\,eV of the gap by a factor of 12, whereas removing $\Delta^v_{p_z}$ changes the peak by 3\,\%. For $\varepsilon_{\rm env}\ge2$ and $\eta=50$\,meV, within 0.4\,eV above the gap, the band-resolved exchange gives a current of up to 1.9\units{} (mean 0.6\units), where main-text Eq.~(1) gives at most 1.1\units{} (mean 0.14--0.39\units). The oscillation of this near-gap current with a
period of $\approx0.1$\,eV is a $\kk$-mesh feature (Fig.~\ref{S:fig:nkripple}). On the $72\times72$ mesh only about 15 distinct
transition energies lie within 0.4\,eV of the gap, and each ring of $\kk$ points leaves a small remainder of nearly cancelling
contributions. In the IPA the amplitude of the oscillation decreases by factors of about 2.5 and 5 from $n_k=72$ to 99 and
135, while the mean current within 0.4\,eV of the gap changes by less than 6\,\% and the main peak by less than 4\,\%.

\begin{table*}[tp]
\caption{Unpolarized injection current ($\mm\parallel x$, $\tau=30$\,fs, full BSE in the $6v\times8c$ basis, HSE-corrected bands,
standard kernel; \units, positions in eV relative to $E_g$; peaks in the band-nesting region) with the band-resolved exchange of
hMo and with $\Delta=30$\,meV. ``ratio'' compares the peak magnitudes and ``weight'' the spectral weights $\int|\sigma|\,d\omega$.}
\label{S:tab:crbr3bse}
\begin{ruledtabular}
\begin{tabular}{cccccccc}
 & \multicolumn{4}{c}{$\eta=50$\,meV} & & \multicolumn{2}{c}{$\eta=25$\,meV} \\
$\varepsilon_{\rm env}$ & CrBr$_3$ exchange & $\Delta=30$\,meV & ratio & weight & & ratio & weight \\
\hline
1 & $+14.9$ ($+0.58$) & $+12.0$ ($+0.58$) & 1.24 & 1.07 & & 2.27 & 1.25 \\
2 & $+15.2$ ($+0.79$) & $+11.8$ ($+0.80$) & 1.30 & 1.02 & & 2.10 & 1.20 \\
3 & $+14.1$ ($+0.91$) & $+13.6$ ($+1.15$) & 1.04 & 1.07 & & 2.01 & 1.38 \\
4 & $+14.4$ ($+0.97$) & $+18.4$ ($+1.20$) & 0.78 & 1.05 & & 1.48 & 1.33 \\
4.5 & $+14.4$ ($+1.23$) & $+20.3$ ($+1.23$) & 0.71 & 1.04 & & 1.17 & 1.33 \\
\end{tabular}
\end{ruledtabular}
\end{table*}

\subsection*{S10.6. Limitations}

The calculation uses a commensurate cell, whereas real interfaces are usually incommensurate or
twisted. The spread over registries (IPA peak ratio 0.47--0.79) indicates the resulting uncertainty. In the heterostructure
the $\Gamma$ valence top rises by about 0.2\,eV relative to the K valence top. This band-offset change is not included,
because only the exchange is transferred to the Wannier model. The equilibrium distance relies on DFT-D3. If D3 overbinds,
Table~\ref{S:tab:crbr3sens} shows that the current decreases by up to a factor of two for 0.4\,\AA.

\section*{S11. Broken \texorpdfstring{$C_3$}{C3}: model for \texorpdfstring{M\lowercase{o}S$_2$/C\lowercase{r}PS$_4$}{MoS2/CrPS4}}
\label{S:sec:crps4}

This section tests the polarization rules of the main text in a model without $C_3$ symmetry, as for
MoS$_2$ on the rectangular antiferromagnet CrPS$_4$.

\subsection*{S11.1. Model}

The rectangular CrPS$_4$ lattice breaks the $C_3$ symmetry of MoS$_2$, and an aligned interface keeps at
most one vertical mirror. We model this with a $C_3$-breaking anisotropy of all hoppings that preserves $M_x$,
\begin{equation}
 H^{\beta}_{ij}(\mathbf L)=H_{ij}(\mathbf L)\Big[1+\beta\,\frac{d_x^2-d_y^2}{d_x^2+d_y^2}\Big],\qquad \mathbf d=\mathbf L+\mathbf t_j-\mathbf t_i,
\end{equation}
where $\mathbf t_i$ is the position of Wannier function $i$ and $\mathbf d$ the in-plane bond vector (on-site and purely
vertical terms are unchanged), with $\beta=3\,\%$, and add
the exchange with $\mm\parallel z$ ($\Delta=30$\,meV). Only $M_x\mathcal T$ remains. By Sec.~S7, light
polarized along or across the mirror plane, and unpolarized light, then drives the injection current along $x$
(perpendicular to the mirror plane) and the shift and ballistic currents along $y$.

\subsection*{S11.2. Results}

\begin{figure*}[tp]
\centering
\includegraphics[width=\textwidth]{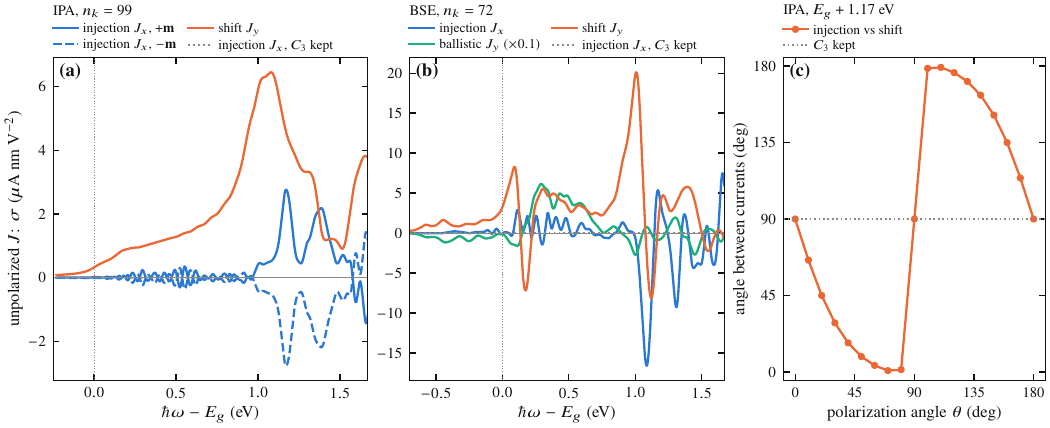}
\caption{MoS$_2$ with a $C_3$-breaking hopping anisotropy ($\beta=3\,\%$, mirror $M_x$ kept) and $\mm\parallel z$
($\Delta=30$\,meV, $\eta=50$\,meV, $\tau=30$\,fs). (a) IPA ($n_k=99$): unpolarized injection current $J_x$ for $\pm\mm$ and
unpolarized shift current $J_y$; dotted: injection $J_x$ without anisotropy. (b) Full BSE ($n_k=72$, $6v\times8c$): unpolarized injection $J_x$,
ballistic $J_y$ ($\times0.1$), and shift $J_y$; dotted: injection $J_x$ without anisotropy. (c) Angle between the injection and shift currents versus linear polarization
angle (IPA, at the injection peak); it is $90^\circ$ for polarization along or across the mirror plane.}
\label{S:fig:c3}
\end{figure*}

Figure~\ref{S:fig:c3} confirms these rules. In the IPA ($n_k=99$), unpolarized light drives an injection
current $J_x$ that reverses with $\mm$ and reaches 2.8\units{} at the band-nesting resonance, 18\,\% of the unpolarized
injection current for in-plane $\mm$ in the same model, while it vanishes ($\le10^{-5}$\units) when $C_3$ is kept. The unpolarized
shift current, which $C_3$ also forbids, appears along $y$ ($+6.5$\units). The forbidden components (injection $J_y$, shift
$J_x$) stay below $10^{-4}$ of the allowed ones. The full BSE ($n_k=72$, $6v\times8c$ basis, PBEsol bands,
$\varepsilon_{\rm env}=1$) obeys the same rules, with relative residuals below $10^{-9}$ (injection $J_y$), $4\times10^{-5}$ (shift
$J_x$), and $5\times10^{-3}$ (ballistic $J_x$, the size of the window error of Sec.~S7; the unpolarized ballistic
current of the $C_3$-symmetric model is $10^{-3}$ of its largest component). In the band-nesting region the unpolarized
injection current $J_x$ reaches 2.9\units{} (21\units{} for $\eta=25$\,meV) and the ballistic current $J_y$ 62\units{}
(135\units), and 1.5 and 22\units{} for $\beta=1\,\%$; a larger injection lobe, $-17$\units, lies at $E_g+1.1$\,eV. The
ballistic current is so sensitive because the large components $\sigma^{y;xx}$ and $\sigma^{y;yy}$ no longer cancel; it grows
linearly with $\beta$. For other polarization angles the injection and shift currents are no longer perpendicular
[Fig.~\ref{S:fig:c3}(c)].

\subsection*{S11.3. Consequence for MoS$_2$/CrPS$_4$}

If the current is measured along the interface mirror plane, as in
Ref.~\cite{S:Asada25}, it contains only the shift and ballistic currents for unpolarized light and for light polarized along or
across the mirror plane. The magnetic injection current flows in the perpendicular
direction for unpolarized light and for light polarized along or across the mirror plane, and it reverses between the two
antiferromagnetic interface configurations.

\section*{S12. Units and magnitudes}
\label{S:sec:units}

For $\EE(t)=\EE e^{-i\omega t}+{\rm c.c.}$ and $J=\sigma EE^*+{\rm c.c.}=2\sigma|E|^2$ (real $\sigma$), the intensity is
$I=2c\varepsilon_0|E|^2$, so that $J=\sigma I/(c\varepsilon_0)$. Hence $1$\units{} corresponds to a sheet current density of 3.8\,pA\,$\mu$m$^{-1}$ at
1\,kW\,cm$^{-2}$ (current per unit width of the illuminated sheet; a device current also depends on the local field and the
collection geometry). The prefactor of Eq.~\eqref{S:eq:J} implemented in our code follows this convention. Unpolarized light of the
same intensity has $\langle E^\nu E^{\lambda*}\rangle=\frac12|E|^2\delta_{\nu\lambda}$, so that
$J_y=\sigma_{\rm unpol}|E|^2=\sigma_{\rm unpol}I/(2c\varepsilon_0)$ with $\sigma_{\rm unpol}=\sigma^{y;xx}+\sigma^{y;yy}$. The
unpolarized injection current then corresponds to $\sim$23\,pA\,$\mu$m$^{-1}$ (suspended) and $\sim$38\,pA\,$\mu$m$^{-1}$
($\varepsilon_{\rm env}=4.5$) at 1\,kW\,cm$^{-2}$ ($\eta=50$\,meV). The same convention, $J=\sigma EE^*+{\rm c.c.}$ with $q=-e$, is used for
the shift current. A brute-force time-domain solution of the IPA equations of motion (velocity gauge, no position operator)
for an independently constructed PBEsol Wannier model of monolayer MoS$_2$ gives $\sigma^{y;yy}=+23.6$\units{} at 2.70\,eV,
compared with $+22.9$\units{} for the IPA of the present model (PBEsol bands).

\begingroup\let\SMoriglabel\label\def\label#1{\SMoriglabel{SM#1}}%
\endgroup

\end{document}